\documentclass[11pt]{amsart}

\usepackage{amsmath,amssymb,mathtools}
\usepackage{hyperref}
\usepackage{float}

\usepackage{amsthm}
\theoremstyle{plain}
\newtheorem{proposition}{Proposition}
\newtheorem{lemma}{Lemma}

\usepackage{tikz}
\usetikzlibrary{arrows.meta,decorations.pathmorphing}
\usepackage{etoolbox}

\pgfdeclaredecoration{fit sines}{initial}{%
  \state{initial}[
    width=0pt,next state=up,
    persistent precomputation={%
      \pgfmathsetmacro\numberofhalfwaves{max(1,round(\pgfdecoratedpathlength/\pgfdecorationsegmentlength))}%
      \pgfmathsetlength\pgfdecorationsegmentlength{\pgfdecoratedpathlength/\numberofhalfwaves}%
    }]{}%
  \state{up}[width=\pgfdecorationsegmentlength,next state=down]{%
    \pgfpathsine{\pgfpoint{.5\pgfdecorationsegmentlength}{.5\pgfdecorationsegmentamplitude}}%
    \pgfpathcosine{\pgfpoint{.5\pgfdecorationsegmentlength}{-.5\pgfdecorationsegmentamplitude}}%
  }%
  \state{down}[width=\pgfdecorationsegmentlength,next state=up]{%
    \pgfpathsine{\pgfpoint{.5\pgfdecorationsegmentlength}{-.5\pgfdecorationsegmentamplitude}}%
    \pgfpathcosine{\pgfpoint{.5\pgfdecorationsegmentlength}{.5\pgfdecorationsegmentamplitude}}%
  }%
  \state{final}{}%
}

\tikzset{gluon/.style={decorate,decoration={fit sines,amplitude=2.5pt,segment length=2.78pt},line width=.4pt}}

\usepackage{subcaption}

\title[Cyclotomic Integrable Boundaries]{Cyclotomic Integrable Boundaries from Four-Dimensional Chern--Simons Theory}
\author{Dong Sheng}
\address{Qiuzhen College, Tsinghua University}

\author{Junya Yagi}
\address{Yau Mathematical Sciences Center, Tsinghua University}

\newcommand{\C}{\mathbb{C}}
\newcommand{\R}{\mathbb{R}}
\newcommand{\Z}{\mathbb{Z}}
\newcommand{\Zeven}{\mathbb{Z}^{\mathrm{even}}}
\newcommand{\Zodd}{\mathbb{Z}^{\mathrm{odd}}}
\newcommand{\pt}{\tilde{p}}
\newcommand{\At}{\widetilde{A}}
\newcommand{\Mt}{\widetilde{M}}
\newcommand{\Pt}{\widetilde{P}}
\newcommand{\gt}{\widetilde{g}}
\newcommand{\Deltat}{\widetilde{\Delta}}
\newcommand{\gf}{\mathfrak{g}}
\newcommand{\hf}{\mathfrak{h}}
\newcommand{\zb}{\bar{z}}
\newcommand{\CC}{\mathcal{C}}
\newcommand{\DC}{\mathcal{D}}
\newcommand{\FC}{\mathcal{F}}
\newcommand{\OC}{\mathcal{O}}
\newcommand{\PC}{\mathcal{P}}
\newcommand{\id}{\mathop{\mathrm{id}}}

\begin{document}

\begin{abstract}
  We construct integrable boundaries from cyclotomic reflection
  orbifolds of four-dimensional Chern--Simons theory. The orbifold
  action combines reflection in the topological plane with an
  order-$n$ rotation of the complex plane and an automorphism of the
  gauge group. The orbifold gives rise to a K-matrix describing
  boundary reflections and, for $n>2$, also modifies the bulk
  R-matrix. Reflection acts on the spectral parameter by a nontrivial
  involution for even $n$ and leaves it invariant for odd $n$. For
  even $n$, we compute the R- and K-matrices to first order in $\hbar$
  and verify the Yang--Baxter and reflection equations to order
  $\hbar^2$. For odd $n$, we establish necessary and sufficient
  conditions for the singular contribution to the K-matrix at order
  $\hbar$ to vanish and for the classical reflection equation to hold.
  When the gauge Lie algebra and its representations are equipped with
  suitable filtrations, the exponentials of the classical r- and
  k-matrices provide exact solutions of the Yang--Baxter and
  reflection equations.
\end{abstract}

\maketitle

\section{Introduction}
\label{sec:introduction}

Four-dimensional Chern--Simons theory provides a gauge-theoretic
construction of two-dimensional integrable models
\cite{Costello,CWY1,CWY2,CY3}. The theory is defined on a product
$M=\Sigma\times C$ of a two-dimensional real manifold $\Sigma$ and a
complex curve $C$, and is topological along $\Sigma$ and holomorphic
along $C$. The crossing of Wilson lines in $\Sigma$, localized at
distinct points of $C$, gives rise to an R-matrix depending on these
points as spectral parameters. The Yang--Baxter equation holds because
topological invariance allows Wilson-line configurations to be
deformed into one another when the lines are separated in $C$.

In this framework, reflecting boundaries can be introduced via
orbifolding. Bittleston and Skinner \cite{BS1} showed that, for
$\Sigma=\R^2$ and $C=\C$, such a boundary arises from a
$\Z_2$ orbifold combining the reflection $(x,y)\mapsto(-x,y)$
of $\Sigma$, the involution $z\mapsto-z$ of $C$, and an involution of
the gauge group. The reflection of a Wilson line at the boundary is
described by a K-matrix. The reflection equation
\cite{Cherednik,Sklyanin}, which expresses the compatibility between
R- and K-matrices, follows from topological invariance in much the
same way as the Yang–Baxter equation.

In the conventional scattering picture, the spectral parameter is
interpreted as the rapidity of a particle, which changes sign upon
reflection. In four-dimensional Chern--Simons theory, however, the
spectral parameter specifies a point on $C$, and there is no a priori
reason to restrict its transformation to a sign reversal. This
observation motivates us to explore the realization of more general
reflecting boundaries in four-dimensional Chern--Simons theory.

In this paper, we generalize the construction of \cite{BS1} to a
cyclotomic reflection orbifold in which the involution $z\mapsto-z$ is
replaced by $z\mapsto\zeta z$, where $\zeta$ is a primitive $n$-th
root of unity. Invariance of the action functional requires the
original gauge-group involution to be replaced by an automorphism that
rescales the invariant bilinear form on the Lie algebra. A notable
feature of our construction is that, for $n>2$, the orbifold modifies
the bulk R-matrix as well.

For even $n$, the spectral parameters of bulk lines take values in
$C/\langle z\mapsto\zeta^2z\rangle$, and reflection induces a
nontrivial involution on this quotient. We compute the R- and
K-matrices to first order in $\hbar$ and verify the Yang--Baxter and
reflection equations to order $\hbar^2$.

For odd $n$, the spectral parameters of bulk lines take values in
$C/\langle z\mapsto\zeta z\rangle$ and as such remain invariant under
reflection, a feature not found in conventional reflecting boundaries.
The invariance of the spectral parameter, however, leads to
obstructions to the perturbative construction of Wilson lines crossing
the reflection locus. We establish a necessary and sufficient
condition for the singular contribution to the K-matrix at order
$\hbar$ to vanish and another for the classical reflection equation to
hold.

We present examples of our construction based on product groups and
filtered Lie algebras. When the gauge Lie algebra and its
representations are equipped with suitable filtrations, the
exponentials of the classical r- and k-matrices provide exact
solutions of the Yang--Baxter and reflection equations. In particular,
for a class of cotangent groups, we obtain polynomial R- and
K-matrices in the adjoint representation for both even and odd $n$.
Cotangent groups also admit representations on spaces of functions in
which the classical r- and k-matrices are realized as differential
operators of order at most one.

Our results suggest several directions for further research. An
important problem is to obtain universal quantum R- and K-matrices and
study the corresponding generalizations of twisted Yangians
\cite{BelliardCrampe}. For odd $n$, the construction of quantum
K-matrices requires identifying the conditions under which the
relevant Wilson lines are well defined to all orders in $\hbar$.
Another direction is to extend the cyclotomic construction to the
trigonometric and elliptic settings; the $n=2$ case has been studied
by Bittleston and Skinner~\cite{BS2}. More ambitiously, it would be
interesting to realize the orbifold through a modification of the
brane construction of four-dimensional Chern--Simons theory
\cite{CostelloYagi,AshwinkumarTanZhao} and use string dualities to
explore integrable boundaries in other settings, including those
relevant to the gauge/Bethe correspondence \cite{NekrasovShatashvili,
  NekrasovShatashviliQuantum, NekrasovShatashviliQuantization}.

The remainder of the paper is organized as follows. In
Section~\ref{sec:cyclotomic}, we formulate the cyclotomic reflection
orbifold for even $n$ and use its Wilson lines to construct an
integrable lattice model with reflecting boundaries and commuting
transfer matrices. In Section~\ref{sec:feynman}, we analyze the
orbifold theory perturbatively using Feynman diagrams. We calculate
the R- and K-matrices to order $\hbar$ and verify the Yang--Baxter and
reflection equations to order $\hbar^2$. In
Section~\ref{sec:examples}, we present examples of the orbifold
construction and obtain exact solutions of the Yang--Baxter and
reflection equations using filtered Lie algebras and their
representations. Finally, in Section~\ref{sec:odd-order}, we extend
the analysis to odd $n$, derive conditions for the perturbative
construction of Wilson lines crossing the reflection locus and for the
validity of the classical reflection equation, and give examples in
which these conditions are satisfied.

\subsection*{Acknowledgments}

This research is supported by the National Natural Science Foundation
of China under Grant No.~12375064.

\subsection*{Use of AI}

The idea of a cyclotomic extension of the construction of \cite{BS1}
was conceived by the authors.  In developing this idea, the authors
made use of ChatGPT (OpenAI; GPT-5.6, GPT-6 and GPT-6.2) as an
interactive research tool to explore mathematical structures, develop
and refine arguments, perform and check calculations, and improve the
exposition of the paper.  The authors take full responsibility for the
scientific content of this work.

\section{Cyclotomic orbifolds and boundary integrability in
  four-dimensional Chern--Simons theory}
\label{sec:cyclotomic}

Throughout this paper, we take $\Sigma=\R^2$ and $C=\C$,
with coordinates $(x,y)$ and $z$, respectively. In
Sections~\ref{sec:cyclotomic}--\ref{sec:examples}, we further assume
that $n$ is even and set $\zeta=e^{2\pi i/n}$.  The parity of an
element of $\Z_n$ is well defined, and we denote the subsets
of even and odd elements by $\Zeven_n$ and
$\Zodd_n$, respectively.

In this section, we construct an integrable lattice model with
reflecting boundaries using Wilson lines in a cyclotomic reflection
orbifold of four-dimensional Chern–Simons theory. We formulate the
orbifold theory, describe its R- and K-matrices, establish the
Yang–Baxter and reflection equations, and explain how to construct
commuting transfer matrices.

\subsection{The orbifold theory}
\label{subsec:orbifold-theory}

The transformation
\begin{equation}\label{eq:beta}
  \beta\colon(x,y,z)\longmapsto(-x,y,\zeta z)
\end{equation}
on $M=\Sigma\times C=\R^2\times\C$ has order $n$. Let
\begin{equation}
  \pi\colon M\longrightarrow\Mt=M/\langle\beta\rangle
\end{equation}
be the quotient map for the action of the cyclic group
$\langle\beta\rangle\simeq\Z_n$ generated by $\beta$. We would like to
construct four-dimensional Chern--Simons theory on the orbifold
$\Mt$.

The gauge field of four-dimensional Chern--Simons theory is a partial
connection
\begin{equation}
  A=A_x\,dx+A_y\,dy+A_{\zb}\,d\zb.
\end{equation}
The theory has the action functional
\begin{equation}
  S_M[A]
  =
  \frac{i}{4\pi} \int_M dz\wedge
  \biggl(\langle A\wedge dA\rangle
  +\frac13\langle A\wedge[A,A]\rangle\biggr),
\end{equation}
with the path-integral weight $\exp(-S_M/\hbar)$.  We impose the
standard boundary condition $A_x=A_y=0$ at $z=\infty$ and assume
suitable decay conditions at infinity in $\Sigma$.

Let $G$ be a complex Lie group and equip its Lie algebra $\gf$ with
a nondegenerate invariant symmetric bilinear form
$\langle-,-\rangle$. To lift the orbifold action to the gauge bundle,
choose an automorphism $\Phi$ of $G$ such that 
\begin{equation}
  \label{eq:Phi-order}
  \Phi^n=1,
\end{equation}
and let
\begin{equation}
  \phi=d\Phi_e\in\operatorname{Aut}(\gf)
\end{equation}
be the induced Lie algebra automorphism. Since $M$ is contractible,
any $G$-bundle $P$ over $M$ is trivial,
\begin{equation}
  P=M\times G.
\end{equation}
Taking the quotient of $P$ by the combined orbifold action
\begin{equation}\label{eq:orbifold-bundle-action}
  (p,g) \longmapsto \bigl(\beta(p),\Phi(g)\bigr)
\end{equation}
yields a $G$-bundle (more precisely, a $\Phi$-twisted orbifold
$G$-bundle) $\Pt$ over $\Mt$.

In the trivialization $P=M\times G$, a gauge transformation of $P$
is represented by a map $g\colon M\to G$. To descend to a gauge
transformation $\gt$ of $\Pt$, it must commute with the orbifold
action \eqref{eq:orbifold-bundle-action}. In other words,
$g(\beta(p))=\Phi(g(p))$ for all $p\in M$, or equivalently,
\begin{equation}\label{eq:g-equivariance}
  \beta^*g=\Phi(g).
\end{equation}

Similarly, a gauge field $A$ on $P$ descends to a partial connection
$\At$ on $\Pt$ if it is equivariant under the orbifold action.
Explicitly, $A_{\beta(p)}(\beta_*v)=\phi(A_p(v))$
for all $p\in M$ and $v\in T_pM$, or equivalently,
\begin{equation}\label{eq:A-equivariance}
  \beta^*A=\phi(A).
\end{equation}
A gauge transformation satisfying \eqref{eq:g-equivariance} preserves
the equivariance condition \eqref{eq:A-equivariance}. Indeed, for
$A^g=gAg^{-1}- ((d_\Sigma+\bar\partial_C)g)g^{-1}$, we have
\begin{equation}
  \beta^*(A^g)
  =(\beta^*A)^{\beta^*g}
  =\phi(A)^{\Phi(g)}
  =\phi(A^g).
\end{equation}

The orbifold action must also be a symmetry of the action functional
$S_M$. Since $\beta$ reverses the orientation of the topological
plane and sends $dz$ to $\zeta\,dz$, the invariance of $S_M$ requires
\begin{equation}
  \label{eq:bilinear-form-scaling}
  \langle\phi(X),\phi(Y)\rangle
  =
  -\zeta^{-1}\langle X,Y\rangle,
  \qquad
  X,Y\in\gf.
\end{equation}
This condition is compatible with $\Phi^n=1$.

Given the orbifold data above satisfying
\eqref{eq:bilinear-form-scaling}, we define four-dimensional
Chern--Simons theory on $\Mt$ as the gauge theory on the orbifold
bundle $\Pt$, whose gauge field is a partial connection $\At$, with
action functional
\begin{equation}\label{eq:orbifold-action}
  S_{\Mt}[\At]
  =
  \frac{1}{n}S_M[A],
  \qquad
  A=\pi^*\At.
\end{equation}
We refer to this gauge theory as the \emph{orbifold theory}, and to
ordinary four-dimensional Chern--Simons theory on $M$, without the
equivariance condition, as the \emph{covering theory}.  We assume that
the orbifold action is free of quantum anomalies, so that the orbifold
theory is consistently defined at the quantum level.

For $n=2$ and $\zeta=-1$, $\Phi$ is involutive and
\begin{equation}
  \langle\phi(X),\phi(Y)\rangle=\langle X,Y\rangle.
\end{equation}
Our construction then reduces to the $\Z_2$ orbifold of~\cite{BS1}.

\subsection{Fundamental domain and reduced gauge symmetries}
\label{subsec:fundamental-domain}

The orbifold structure determines both the identification of points in
spacetime and the gauge symmetry that remains at each point. To
describe the orbifold explicitly, we choose a fundamental domain for
the action of $\langle\beta\rangle$ and examine the stabilizers of
points under this action. The fundamental domain and the reduced gauge
symmetries will play important roles in our discussion of Wilson lines
in the next subsection.

A fundamental domain for the action of $\langle\beta\rangle$ can be
chosen within the region $x\geq0$, with $0\leq\arg z<4\pi/n$ for
$x > 0$ and $z\neq0$. Indeed, $\beta$ exchanges the half-spaces $x>0$
and $x<0$, whereas $\beta^2$ preserves each half-space and acts on
$z$ by multiplication by $\zeta^2$. The hypersurface $x=0$ is
preserved by the entire group $\langle\beta\rangle$, so the angular
range can be reduced by half there.  The fundamental domain is thus given by
\begin{multline}\label{eq:fundamental-domain}
    \FC={}
    \{x>0,\ z\neq0,\ 0\leq\arg z< 4\pi/n\}
    \\
    \cup \{x=0,\ z\neq0,\ 0\leq\arg z< 2\pi/n\}
    \cup \{x\geq0,\ z=0\}.
\end{multline}

The gauge symmetry at a point $p$ is determined by its stabilizer
under $\langle\beta\rangle$. If $\beta^\ell(p)=p$, the equivariance
condition \eqref{eq:g-equivariance} on gauge transformations implies
\begin{equation}
  g(p)=g(\beta^\ell(p))=\Phi^\ell(g(p)).
\end{equation}
Thus, the gauge group at $p$ is restricted to the subgroup
\begin{equation}
  G^{\Phi^\ell}=\{g\in G\mid\Phi^\ell(g)=g\}.
\end{equation}
At points with $z\neq0$, the stabilizer is trivial, so the gauge group
remains $G$, including along $x=0$. At $z=0$, however, the gauge
symmetry is reduced to $G^{\Phi^2}$ for $x>0$ and $G^\Phi$ for $x=0$.
The gauge groups at different loci are summarized in
Table~\ref{tab:reduced-gauge-groups}.

\begin{table}
  \centering
  \begin{tabular}{c|cc}
    & $z\neq0$ & $z=0$ \\
    \hline
    $x\neq0$ & $G$ & $G^{\Phi^2}$ \\
    $x=0$ & $G$ & $G^\Phi$
  \end{tabular}
  \caption{Gauge groups at different loci of the even-$n$ orbifold.}
  \label{tab:reduced-gauge-groups}
\end{table}

For $n>2$, both $\gf^{\phi^2}$ and $\gf^\phi$ are isotropic
subalgebras of $\gf$, as follows from
\eqref{eq:bilinear-form-scaling}, and the invariant bilinear form
vanishes on the Lie algebras of the reduced gauge groups.  The action
functional is well defined even on the loci of reduced gauge symmetry
because the transverse components and derivatives of the gauge field
need not take values in the reduced Lie algebras.

\subsection{Wilson lines}
\label{subsec:wilson-lines}

A Wilson line in four-dimensional Chern--Simons theory is supported
on an oriented curve $\gamma$ in the topological plane $\Sigma$, at
a fixed point $z\in\C$. At the classical level, a Wilson line is
defined by the holonomy of the gauge field along $\gamma$, evaluated
in a chosen representation $\rho\colon G\to\operatorname{GL}(V)$:
\begin{equation}\label{eq:wilson-line-holonomy}
  W_\rho(\gamma,z)
  =\rho\biggl(\PC\exp\biggl(-\int_\gamma A\biggr)\biggr).
\end{equation}
We use the same notation for a representation of a Lie group and the
induced representations of its Lie algebra and universal enveloping
algebra.

In the orbifold theory, a Wilson line is represented in the covering
theory by a $(\beta,\Phi)$-invariant configuration of Wilson lines
whose supports project to a connected curve in $\Mt$. We construct
such a configuration by taking the orbit of a Wilson line in the
covering theory. Choose a Wilson line with connected support
$\gamma_0\subset\Sigma\times\{z\}$, carrying a representation $\rho$
of $G$. Its $p$-th image under the orbifold action is supported on
\begin{equation}
  \beta^p(\gamma_0)\subset\Sigma\times\{\zeta^p z\}
\end{equation}
and carries the representation
\begin{equation}\label{eq:orbifold-image-representations}
  \rho_p=\rho\circ\Phi^{-p},\qquad p\in\Z_n.
\end{equation}
Indeed, since $(\beta^p)^*A=\phi^p(A)$, we have
\begin{equation}
  \rho_p\bigl((\beta^p)^*A\bigr)=\rho(A),
\end{equation}
so the Wilson line coupling is preserved by the combined action of
$\beta$ and $\Phi$. The orbit of the Wilson line is therefore given by
\begin{equation}
  \left\{\bigl(\beta^p(\gamma_0),\rho\circ\Phi^{-p}\bigr)
  \right\}_{p\in\Z_n}.
\end{equation}

The preceding description applies to Wilson lines supported away
from the fixed-point loci of the orbifold action.%
\footnote{If $\gamma_0$ intersects a locus with reduced gauge symmetry,
  the Wilson line remains well defined since its representation is a
  representation of $G$.}
At a point with a nontrivial stabilizer, the gauge symmetry is
reduced, as discussed in
Section~\ref{subsec:fundamental-domain}. Consequently, a Wilson line
supported entirely on such a locus may carry a representation of the
reduced gauge group; Wilson lines supported at $z=0$ may carry
representations of $G^{\Phi^2}$ for $x>0$, or of $G^\Phi$ for
$x=0$. These representations need not extend to representations of
$G$.

The preimage of such a Wilson line may contain fewer than $n$ distinct
Wilson lines.  If its support is fixed by $\beta^\ell$ and it carries
a representation $\sigma$ of $G^{\Phi^\ell}$, its preimage may consist
of only $\ell$ distinct Wilson lines, supported on the images of
$\gamma_0$ under $\beta^p$, $p=0,\ldots,\ell-1$. The orbit closes
after $\ell$ steps because $\beta^\ell(\gamma_0)=\gamma_0$ and
$\Phi^\ell$ acts trivially on $G^{\Phi^\ell}$.

The dependence of the allowed representations on the support of a
Wilson line constrains its possible deformations. A Wilson line
supported on a locus with reduced gauge group $G^{\Phi^\ell}$ can be
deformed into a locus with reduced gauge group
$G^{\Phi^k}\subset G^{\Phi^\ell}$: the support of its preimage deforms
accordingly, and its representation restricts from $G^{\Phi^\ell}$ to
$G^{\Phi^k}$. The reverse direction is not always possible. A Wilson
line supported on the $G^{\Phi^k}$ locus admits such a deformation if
its representation extends to $G^{\Phi^\ell}$ and its preimage
contains an orbit of $\ell$ Wilson lines. These occupy $k$ distinct
supports on the $G^{\Phi^k}$ locus and separate into $\ell$ supports on
the $G^{\Phi^\ell}$ locus. A Wilson line represented by an orbit with
only $k$ elements cannot be deformed in this way.

We now describe Wilson lines in the fundamental domain chosen in
Section~\ref{subsec:fundamental-domain}, in a form adapted to the
integrable lattice models considered below. We distinguish between
\emph{bulk Wilson lines}, whose supports are not entirely contained
in $x=0$, and \emph{boundary Wilson lines}, which are supported on
$x=0$. Their representatives in the fundamental domain will be
called \emph{bulk lines} and \emph{boundary lines}, respectively.
This terminology refers to the support of a line, not to whether it
can be deformed into the bulk.

Consider a connected component of a bulk Wilson line in the region
$x\neq0$. Its preimage in $M$ contains a unique connected component in
the fundamental domain; let $z$ be its position in $C$ and let $\rho$
be its representation. For $z=0$, we take its preimage to be the
minimal orbit consisting of two Wilson lines. We label the
corresponding segment of the bulk line by
\begin{equation}
  (\rho,z).
\end{equation}

Suppose that a bulk Wilson line at $z\neq0$ crosses $x=0$.
Continuing this component through $x=0$ gives a component with
$x<0$. To return it to the fundamental domain, we apply $\beta^r$,
where $r\in\Zodd_n$ is chosen so that
\begin{equation}
  0\leq\arg(\zeta^r z)<\frac{4\pi}{n}.
\end{equation}
In the fundamental domain, the two components are represented as the
incident and reflected segments of a bulk line meeting the boundary
$x=0$. We denote the label of the reflected segment by
$(\rho',z')$. Concretely, we can take $r=1$ when $0\leq\arg z<2\pi/n$,
and $r=-1$ when $2\pi/n\leq\arg z<4\pi/n$. Reflection therefore acts
by
\begin{equation}\label{eq:reflected-label}
  (\rho,z)\longmapsto(\rho',z')=
  \begin{cases}
    (\rho\circ\Phi^{-1},\zeta z),
    & 0\leq\arg z<\dfrac{2\pi}{n},\\[6pt]
    (\rho\circ\Phi,\zeta^{-1}z),
    & \dfrac{2\pi}{n}\leq\arg z<\dfrac{4\pi}{n}.
  \end{cases}
\end{equation}
For $n=2$, the reflection sends $z\mapsto-z$, as in \cite{BS1}.

We next turn to boundary Wilson lines, which are supported along $x=0$
at a fixed complex coordinate $w$. For $w\ne0$, the gauge group is not
reduced, so a boundary line carries a representation $\sigma$ of
$G$. At $w=0$, the gauge group is $G^\Phi$, and $\sigma$ may be a
representation that does not extend to $G$.  We label a boundary line
in either case by
\begin{equation}
  (\sigma,w).
\end{equation}
Note that a boundary line at $w\ne0$ can be moved away from $x=0$; we
will nevertheless call it a boundary line when supported there.

At the quantum level, Wilson lines in four-dimensional Chern--Simons
theory on $\R^2\times\C$ with a simple gauge algebra $\gf$ are
described by representations of the Yangian $Y_\hbar(\gf)$
\cite{CWY1,CWY2}. For a general quadratic Lie algebra $\gf$,
we expect Wilson lines to be specified by representations of an
analogous quantum algebra. Not every representation of $\gf$
necessarily admits a lift to a representation of this quantum
algebra. Still, our perturbative calculations of Wilson-line
interactions are restricted to first order in $\hbar$, for which only
the underlying Lie algebra representations enter. We therefore work
with classical representations without specifying their quantum
deformations.

Quantum Wilson lines also exhibit a framing anomaly \cite{CWY1}:
changing their tangent direction requires a modification of their
quantum representation. We denote by $\theta$ the angle of the
oriented tangent to a Wilson line, measured from the positive
$y$-direction toward the positive $x$-direction. We use $\theta=0$ as
the reference direction at which the classical representation $\rho$
is specified. At other angles, the quantum representation, which
depends on the spectral parameter $z$, is understood to include the
framing correction. For a simple gauge algebra, the framing correction
can be expressed as a shift of $z$, whereas for a general quadratic
Lie algebra it may require a more general modification of the quantum
representation. We leave its detailed analysis for future work.

\subsection{The R-matrix and the Yang--Baxter equation}
\label{subsec:r-matrix-ybe}

The familiar picture from ordinary four-dimensional Chern--Simons
theory persists in the bulk.  A transverse crossing of two bulk lines
produces an R-matrix, and the Yang--Baxter equation follows from
topological invariance in the directions of $\Sigma$.

\begin{figure}[t]
  \centering

  \begin{subfigure}[b]{0.28\textwidth}
    \centering
    \begin{tikzpicture}[>=Stealth, font=\scriptsize]
      \draw[->] (180+45:1) node[below, xshift=-5pt] {$(\rho_1,z_1)$} -- (45:1);

      \draw[->] (-45:1) node[below, xshift=5pt] {$(\rho_2,z_2)$} -- (180-45:1);

%      \draw [-] (45:0.2) arc[start angle=45, end angle=90+45, radius=0.2] node[above] {$\theta$};
    \end{tikzpicture}
    \caption{}
    \label{fig:R}
  \end{subfigure}
  \qquad
  \begin{subfigure}[b]{0.45\textwidth}
    \centering
    \begin{tikzpicture}[>=Stealth, font=\scriptsize, baseline={(0,0)}]
      \draw[->] (-30:0.9) node[below] {$3$} -- (150:0.9);
      \draw[->, shift={(0,-0.2)}] (-150:0.9) node[below] {$1$} -- (30:0.9);
      \draw[->, shift={(-0.2,0)}] (-90:0.9) node[below] {$2$} -- (90:0.9);
    \end{tikzpicture}
    =
    \begin{tikzpicture}[>=Stealth, font=\scriptsize, baseline={(0,0)}]
      \draw[->] (-30:0.9) node[below] {$3$} -- (150:0.9);
      \draw[->, shift={(0,0.2)}] (-150:0.9) node[below] {$1$} -- (30:0.9);
      \draw[->, shift={(0.2,0)}] (-90:0.9) node[below] {$2$} -- (90:0.9);
    \end{tikzpicture}
    \caption{\label{fig:YBE}}
  \end{subfigure}

  \caption{(a) The R-matrix. (b) The Yang--Baxter equation.}
  \label{fig:R-YBE}
\end{figure}
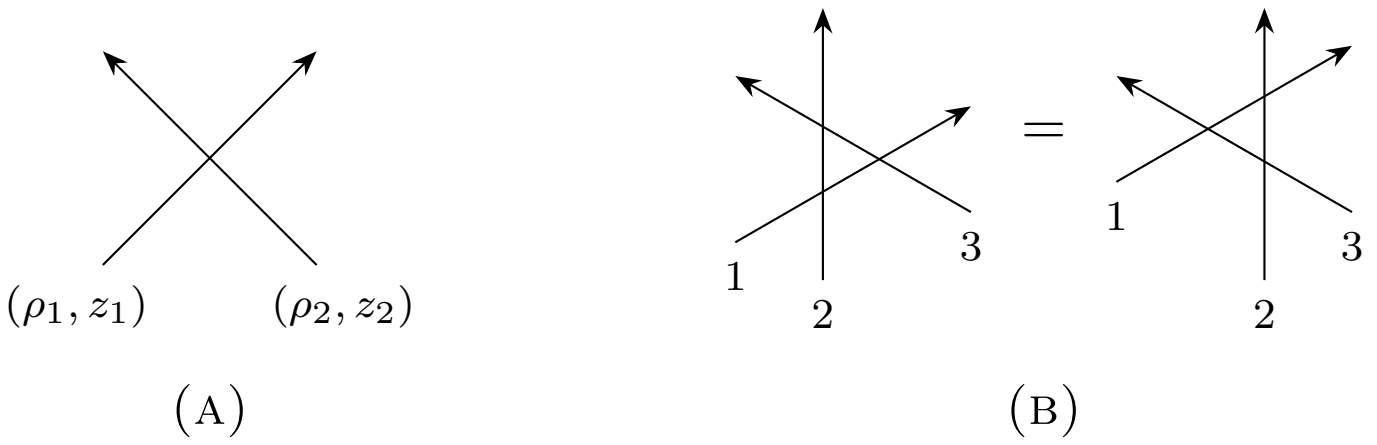

Consider the crossing of two bulk lines labeled by $(\rho_1,z_1)$ and
$(\rho_2,z_2)$, with $z_1\ne z_2$, as shown in Figure~\ref{fig:R}. Let
$\theta_1$ and $\theta_2$ denote the angles of their oriented
tangents, as defined in Section~\ref{subsec:wilson-lines}. The
crossing defines an operator
\begin{equation}
  R_{\rho_1,\rho_2}(z_1,z_2;\theta_1,\theta_2)
  \in
  \operatorname{End}(V_{\rho_1}\otimes V_{\rho_2}),
\end{equation}
where $V_{\rho_i}$ is the representation space of $\rho_i$.  We retain
the tangent angles as arguments to account for the framing anomaly.

Suppose that three bulk lines labeled by $(\rho_i,z_i)$, with tangent
angles $\theta_i$, $i=1,2,3$, and pairwise distinct complex coordinates
$z_i$, are arranged in the two configurations shown in
Figure~\ref{fig:YBE}. Define
\begin{equation}
  R_{ij}
  :=R_{\rho_i,\rho_j}(z_i,z_j;\theta_i,\theta_j),
  \qquad 1\leq i<j\leq 3,
\end{equation}
acting on the $i$-th and $j$-th factors of
$V_{\rho_1}\otimes V_{\rho_2}\otimes V_{\rho_3}$ and as the identity
on the remaining factor. The two configurations are related by a
topological deformation of the Wilson lines. Since the lines are
supported at distinct points of the complex plane, this deformation
can be performed without intersections in four-dimensional spacetime.
By topological invariance, the two configurations define the same
operator, leading to the Yang--Baxter equation
\begin{equation}\label{eq:yang-baxter}
  R_{12}R_{13}R_{23}
  =
  R_{23}R_{13}R_{12}.
\end{equation}

The R-matrix satisfies further relations, known as \emph{unitarity}
and \emph{crossing unitarity}, corresponding to the local deformations
shown in Figure~\ref{fig:unitarity-isotopies}.  To express these
relations, let $P$ denote the permutation of tensor factors,
$P(v_1\otimes v_2)=v_2\otimes v_1$, and define
\begin{equation}\label{eq:R21-definition}
 R_{\rho_1,\rho_2}^{21}(z_1,z_2;\theta_1,\theta_2)
 :=P R_{\rho_1,\rho_2}(z_1,z_2;\theta_1,\theta_2)P.
\end{equation}
The superscript $21$ exchanges only the tensor factors, not the
spectral parameters.  If the tangent angles at the left and right
crossings are $\theta_i$ and $\theta_i'$, respectively, the unitarity
relation reads
\begin{equation}\label{eq:geometric-unitarity}
  R_{\rho_2,\rho_1}^{21}(z_2,z_1;\theta_2',\theta_1')
  R_{\rho_1,\rho_2}(z_1,z_2;\theta_1,\theta_2)
  =1.
\end{equation}
The crossing unitarity relations, obtained by reversing the
orientation of either Wilson line, are
\begin{align}\label{eq:geometric-crossing-unitarity-1}
  R_{\rho_1,\rho_2}(z_1,z_2;\theta_1',\theta_2')^{t_1}
  R_{\rho_2,\rho_1}^{21}(z_2,z_1;\theta_2,\theta_1)^{t_1}
  &= 1,
  \\
\label{eq:geometric-crossing-unitarity-2}
  R_{\rho_1,\rho_2}(z_1,z_2;\theta_1',\theta_2')^{t_2}
  R_{\rho_2,\rho_1}^{21}(z_2,z_1;\theta_2,\theta_1)^{t_2}
  &= 1.
\end{align}
Here $t_i$ denotes the transpose in the $i$-th tensor factor. The
quantum interpretation of these relations requires appropriate framing
corrections. We will verify them only to first order in $\hbar$, where
the framing anomaly does not appear.

\newcommand{\unitarity}[1][]{%
  \begingroup
  \def\upperarrow{->}%
  \def\lowerarrow{->}%
  \ifstrequal{#1}{c1}{\def\upperarrow{<-}}{}%
  \ifstrequal{#1}{c2}{\def\lowerarrow{<-}}{}%
  \begin{tikzpicture}[>=Stealth, line cap=round, scale=0.55,
      font=\small, every node/.style={inner sep=1pt}]
    \draw[\upperarrow] (0,0.55)
      .. controls (0.85,0.55) and (1.0,-0.55) .. (2,-0.55)
      .. controls (3,-0.55) and (3.15,0.55) .. (4,0.55);
    \draw[\lowerarrow] (0,-0.55)
      .. controls (0.85,-0.55) and (1.0,0.55) .. (2,0.55)
      .. controls (3,0.55) and (3.15,-0.55) .. (4,-0.55);
    \node[anchor=east, font=\scriptsize] at (-0.10,0.55) {$1$};
    \node[anchor=east, font=\scriptsize] at (-0.10,-0.55) {$2$};
    \node at (4.44,0) {$=$};
    \draw[\upperarrow] (4.83,0.55)--(6.38,0.55);
    \draw[\lowerarrow] (4.83,-0.55)--(6.38,-0.55);
  \end{tikzpicture}%
  \endgroup
}

\begin{figure}[t]
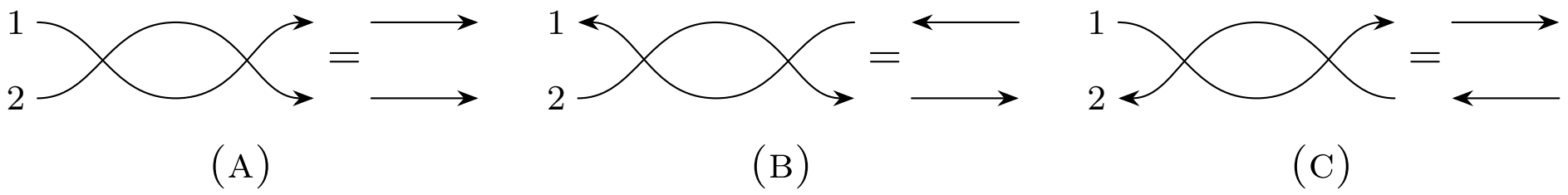

  \centering
  \begin{subfigure}[t]{0.32\textwidth}
    \centering
    \unitarity
    \caption{}
  \end{subfigure}%
  \hfill
  \begin{subfigure}[t]{0.32\textwidth}
    \centering
    \unitarity[c1]
    \caption{}
  \end{subfigure}%
  \hfill
  \begin{subfigure}[t]{0.32\textwidth}
    \centering
    \unitarity[c2]
    \caption{}
  \end{subfigure}
  \caption{(a) Unitarity relation. (b), (c) The crossing unitarity
    relations.}
  \label{fig:unitarity-isotopies}
\end{figure}

In addition to these relations, the R-matrix obeys an identity arising
from the orbifold symmetry. Configurations related by the orbifold
action define the same R-matrix, with the appropriate identification
of their representation spaces. Let $(\rho_i',z_i')$ denote the
reflected label of $(\rho_i,z_i)$, as defined in
Section~\ref{subsec:wilson-lines}. Reflecting both Wilson lines
reverses the order of their crossing, giving
\begin{equation}\label{eq:orbifold-R-reflection}
  R_{\rho_2',\rho_1'}^{21}
    (z_2',z_1';-\theta_2,-\theta_1)
  =R_{\rho_1,\rho_2}
    (z_1,z_2;\theta_1,\theta_2).
\end{equation}
Since reflection of the labels is involutive, applying this identity
to the pair $(\rho_1',z_1')$ and $(\rho_2,z_2)$ also yields
\begin{equation}\label{eq:orbifold-R-mixed}
  R_{\rho_1',\rho_2}
    (z_1',z_2;-\theta_1,\theta_2)
  =R_{\rho_2',\rho_1}^{21}
    (z_2',z_1;-\theta_2,\theta_1).
\end{equation}

\subsection{The K-matrix and the reflection equation}
\label{subsec:k-matrix-reflection}

When a bulk line meets a boundary line, it is reflected with a
transformed label, and the reflection produces a K-matrix. Topological
invariance in the directions of $\Sigma$ then implies the reflection
equation.

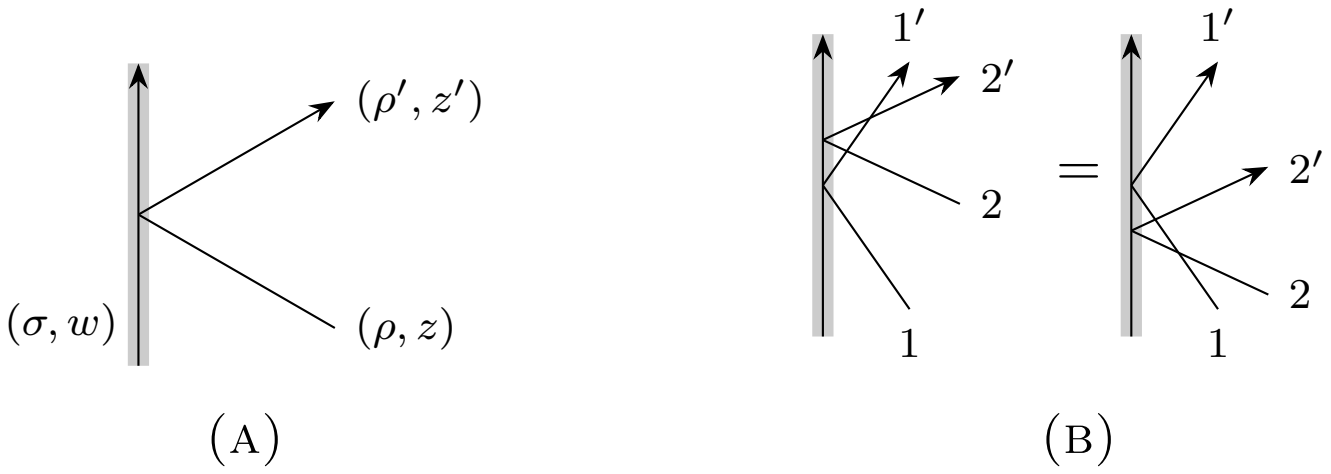
\begin{figure}[t]
  \centering

  \begin{subfigure}[b]{0.28\textwidth}
    \centering

    \begin{tikzpicture}[>=Stealth, font=\scriptsize]
      \def\rad{1.5}
      \def\theta{30}

      \draw[line width=4pt, black!20] (0,-1) -- (0,1);

      \draw[->]
        (0,-1)
        node[above left] {$(\sigma,w)$}
        -- (0,1);

      \draw[-]
        (-\theta:\rad)
        node[right] {$(\rho,z)$}
        -- (0,0);

      \draw[->]
        (0,0) -- (\theta:\rad)
        node[right] {$(\rho',z')$};
    \end{tikzpicture}

    \caption{}
    \label{fig:K}
  \end{subfigure}
  \qquad
  \begin{subfigure}[b]{0.45\textwidth}
    \centering

    \begin{tikzpicture}[>=Stealth, font=\scriptsize, baseline={(0,0)}]
      \draw[line width=4pt, black!20] (0,-1) -- (0,1);
      \draw[->] (0,-1) -- (0,1);

      \draw[-] (-55:1) node[below] {$1$} -- (0,0);
      \draw[->] (0,0) -- (55:1) node[above] {$1'$};

      \draw[-, shift={(0,0.3)}]
        (-25:1) node[right] {$2$} -- (0,0);
      \draw[->, shift={(0,0.3)}]
        (0,0) -- (25:1) node[right] {$2'$};
    \end{tikzpicture}
    =
    \begin{tikzpicture}[>=Stealth, font=\scriptsize, baseline={(0,0)}]
      \draw[line width=4pt, black!20] (0,-1) -- (0,1);
      \draw[->] (0,-1) -- (0,1);

      \draw[-] (-55:1) node[below] {$1$} -- (0,0);
      \draw[->] (0,0) -- (55:1) node[above] {$1'$};

      \draw[-, shift={(0,-0.3)}]
        (-25:1) node[right] {$2$} -- (0,0);
      \draw[->, shift={(0,-0.3)}]
        (0,0) -- (25:1) node[right] {$2'$};
    \end{tikzpicture}

    \caption{}
    \label{fig:reflection}
  \end{subfigure}

  \caption{(a) The K-matrix. The gray line represents the boundary
    line at $x=0$. (b) The reflection equation.}
  \label{fig:K-reflection}
\end{figure}

Consider the reflection of a bulk line labeled by $(\rho,z)$
from a boundary line labeled by $(\sigma,w)$, as shown in
Figure~\ref{fig:K}. Let $-\theta<0$ denote the tangent angle of the
incident bulk line. The reflected line has label $(\rho',z')$, as
determined by \eqref{eq:reflected-label}, and tangent angle $\theta$.
The reflection defines an operator
\begin{equation}\label{eq:K-definition}
  K_{\sigma,\rho}(w,z;\theta)\colon
  W_\sigma\otimes V_\rho
  \longrightarrow
  W_\sigma\otimes V_{\rho'},
\end{equation}
where $W_\sigma$ denotes the representation space of the boundary
Wilson line.

For $w\ne0$, the boundary line can be moved into the region $x>0$.
The resulting configuration consists of a crossing before reflection,
followed by reflection with the boundary line in the trivial
representation $\mathbf 1$ and a crossing after reflection. Topological
invariance leads to the equality
\begin{equation}\label{eq:K-crossing-relation}
  \begin{aligned}
  K_{\sigma,\rho}(w,z;\theta)
  =R_{\rho',\sigma}^{21}(z',w;\theta,0)
   \bigl(\id_{W_\sigma}\otimes K_{\mathbf 1,\rho}(0,z;\theta)\bigr)
   R_{\sigma,\rho}(w,z;0,-\theta)
  \end{aligned}
\end{equation}
for $w\ne0$.  We check this relation to order $\hbar$ in
Section~\ref{subsec:k-matrix}.

Suppose that two bulk Wilson lines labeled by $(\rho_i,z_i)$, with
tangent angles $\theta_i$, $i=1,2$, interact with a boundary Wilson
line labeled by $(\sigma,w)$, as shown in
Figure~\ref{fig:reflection}. Denote the reflected labels by
$(\rho_i',z_i')$ and define
\begin{equation}
  K_i:=K_{\sigma,\rho_i}(w,z_i;\theta_i),\qquad i=1,2.
\end{equation}
Write $R_{ab}$ for the R-matrix associated with the crossing of the
segments labeled $a$ and $b$, with the spectral parameters, tangent
angles, and tensor ordering understood. The equivalence of the two
configurations gives the reflection equation
\begin{equation}\label{eq:reflection-equation}
  R_{2'1'} K_2 R_{1'2} K_1 = K_1 R_{2'1} K_2 R_{12}.
\end{equation}
Note that \eqref{eq:orbifold-R-reflection} and
\eqref{eq:orbifold-R-mixed} imply $R_{2'1'} = R_{12}$ and
$R_{1'2} = R_{2'1}$, respectively.

\subsection{Transfer matrices and the integrable lattice model}
\label{subsec:transfer-matrices}

The bulk and boundary Wilson lines introduced above can be used to
construct an integrable lattice model on a strip.  To obtain two
boundaries from a single orbifold construction, we compactify the
$x$-direction so that $x \in \R/2\Z$.  Then the reflection
$x \mapsto -x$ has two fixed points, $x=0$ and $x=1$, and we take
\begin{equation}
  0 \leq x \leq 1
\end{equation}
as the fundamental interval.  We regard the $x$-direction as
horizontal and the $y$-direction as vertical, with the positive
directions pointing rightward and upward, respectively.

In the interior of the strip, place $N$ vertical bulk lines oriented
upward, with labels $(\rho_i,z_i)$ at positions $x=x_i$, $i=1,\ldots,N$,
ordered from left to right. Along the edges $x=0$ and $x=1$, place
upward boundary lines with labels $(\sigma_0,w_0)$ and
$(\sigma_1,w_1)$, respectively. A transfer matrix is built from a
horizontal line with label $(\tau_1,u_1)$ that traverses the strip
leftward, reflects from the boundary at $x=0$, returns rightward, and
finally reflects from the boundary at $x=1$. The first reflection
changes its label according to \eqref{eq:reflected-label}, and the
second restores the original label.  In the covering theory, the
horizontal line is a Wilson loop winding around the compactified
$x$-direction. Its projection to the strip gives the usual double row
of the reflection construction \cite{Sklyanin}.

Each crossing of the horizontal line with a vertical bulk line
contributes an R-matrix, and each reflection at a boundary contributes
a K-matrix. The matrix elements of these operators serve as the local
Boltzmann weights of a two-dimensional lattice model.  Taking the
trace over the representation space of the horizontal line defines a
transfer matrix $T_{\tau_1}(u_1)$, which acts on the tensor product of the
representation spaces of the vertical bulk and boundary lines.

Now introduce a second such horizontal line with label $(\tau_2,u_2)$
below the first one so that the resulting configuration represents the
product $T_{\tau_1}(u_1)\allowbreak T_{\tau_2}(u_2)$. If $u_2$ is neither $u_1$
nor its image
under reflection, topological invariance allows us to exchange the
vertical positions of the two lines without changing the operator
product.  Thus,
\begin{equation}
 [T_{\tau_1}(u_1),T_{\tau_2}(u_2)]=0.
  \label{eq:commuting-transfer-matrices}
\end{equation}
The existence of this commuting family of transfer matrices
establishes the integrability of the lattice model.

\section{Feynman diagram calculations in the orbifold theory}
\label{sec:feynman}

In this section, we compute the leading perturbative contributions to
the R- and K-matrices introduced in Section~\ref{sec:cyclotomic} and
verify the Yang--Baxter and reflection equations through order
$\hbar^2$.

\subsection{The orbifold propagator}
\label{subsec:orbifold-propagator}

We construct the propagator of the orbifold theory from that of the
covering theory using the method of images.  Let
\begin{equation}
  \Deltat(\pt,\pt')
  = \langle\At(\pt)\wedge \At(\pt')\rangle_{\Mt},
  \qquad
  \Delta(p,p') = \langle A(p)\wedge A(p')\rangle_M
\end{equation}
denote the two propagators. Here $\pt,\pt'\in\Mt$,
$p,p'\in M$, and the expectation values are taken in the free theories
around the trivial connection.

In the covering theory, we choose a gauge that is compatible with the
orbifold action.  We define
\begin{equation}
  D=(D^i)_{i=x,y,\zb} =(\partial_x,\partial_y,4\partial_z)
\end{equation}
and impose the gauge condition
\begin{equation}
  D^iA_i=\partial_x A_x+\partial_y A_y+4\partial_z A_{\zb}=0.
\end{equation}
This gauge condition is invariant under the orbifold action since
$A \mapsto D^i A_i$ commutes with $\phi^{-1}\beta^*$.

Let $C\in\gf\otimes\gf$ be the inverse tensor of the
invariant bilinear form $\langle-,-\rangle$. Given a basis $\{t_a\}$
of $\gf$ and its dual basis $\{t^a\}$, we have
\begin{equation}\label{eq:casimir}
  C=\sum_a t_a\otimes t^a.
\end{equation}
A convenient choice of propagator in this gauge is
\begin{equation}\label{eq:cover-propagator}
  \Delta(p,p')
  =-\frac{\hbar C}{4\pi}
    \varepsilon_{ijk}D^k
    \frac{1}{|p-p'|^2}
    \,dx^i\wedge dx'^j,
\end{equation}
where $\varepsilon_{xy\zb}=1$, $D^k$ acts on the first argument, and
$|p-p'|^2=(x-x')^2+(y-y')^2+|z-z'|^2$.

The propagator transforms as
$(\beta\times\beta)^*\Delta=-\zeta^{-1}\Delta$, and the condition
\eqref{eq:bilinear-form-scaling} implies
\begin{equation}
  (\phi\otimes\phi)C = -\zeta^{-1}C.
\end{equation}
Thus the propagator in the covering theory satisfies
\begin{equation}\label{eq:cover-propagator-covariance}
  (\beta\times\beta)^*\Delta=(\phi\otimes\phi)\Delta.
\end{equation}
This is precisely the covariance relation required by the equivariance
condition \eqref{eq:A-equivariance} on the gauge field.

The propagator of the orbifold theory can be constructed by projecting
the covering-theory propagator onto equivariant fields.  The projector
is the average of the orbifold group action:
\begin{equation}\label{eq:equivariant-projector}
  \Pi=\frac1n\sum_{p\in\Z_n} (\phi^{-1}\beta^*)^p.
\end{equation}
Taking into account the prefactor $1/n$ in the action functional
\eqref{eq:orbifold-action} of the orbifold theory, we have
\begin{equation}\label{eq:orbifold-propagator-double}
  \Deltat=n(\Pi\otimes\Pi)\Delta.
\end{equation}
Using the covariance relation \eqref{eq:cover-propagator-covariance},
this expression reduces to
\begin{equation}\label{eq:orbifold-propagator}
  \Deltat
  = \sum_{p\in\Z_n} \bigl((\phi^{-1}\beta^*)^p\otimes 1\bigr)\Delta
  = \sum_{p\in\Z_n} \bigl(1 \otimes(\phi^{-1}\beta^*)^p\bigr)\Delta.
\end{equation}
Here and below, we use $(\phi^{-1}\beta^*) \otimes 1$ as shorthand
for $(\phi^{-1} \otimes 1)(\beta \times 1)^*$, and similarly for the
action on the second factor.  These are two equivalent forms of the
method-of-images formula, with the sums running over the images of the
first and second points, respectively.

The orbifold propagator also respects the reduced gauge symmetries on
loci with nontrivial stabilizers. By equivariance, the pullback of
$\Deltat$ to the fixed-point locus of $\beta^\ell$ in its first argument
is invariant under $\phi^\ell\otimes1$. An analogous statement holds
for the second argument. Hence, the pullback of the propagator to the
product of the fixed-point loci of $\beta^k$ and $\beta^\ell$ takes
values in $\gf^{\phi^k}\otimes\gf^{\phi^\ell}$.

\subsection{The R-matrix}
\label{subsec:r-matrix}

We begin with the perturbative calculation of the R-matrix associated
with the crossing of two bulk Wilson lines in Figure~\ref{fig:R}.  The
R-matrix can be expanded in powers of $\hbar$ as
\begin{equation}
  R_{\rho_1,\rho_2}(z_1,z_2;\theta_1,\theta_2)
  = \sum_{\alpha = 0}^\infty \hbar^\alpha
    R^{(\alpha)}_{\rho_1,\rho_2}(z_1,z_2;\theta_1,\theta_2),
\end{equation}
with $R^{(0)}_{\rho_1,\rho_2} = 1$.  Below we compute the first-order
coefficient
\begin{equation}
  r_{\rho_1,\rho_2}(z_1,z_2)
  := R^{(1)}_{\rho_1,\rho_2}(z_1,z_2;\theta_1,\theta_2)
\end{equation}
by evaluating Feynman diagrams.  As we will see, it is independent of
the tangent angles $\theta_1,\theta_2$.

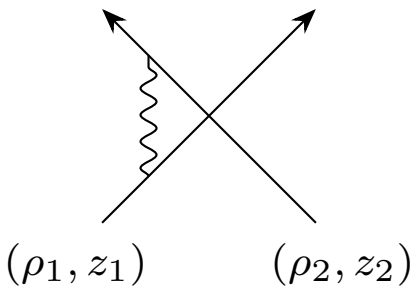
\begin{figure}[t]
  \centering
  \begin{tikzpicture}[>=Stealth, font=\scriptsize]
    \draw[->] (180+45:1) node[below, xshift=-5pt]
      {$(\rho_1,z_1)$} -- (45:1);
    \draw[->] (-45:1) node[below, xshift=5pt]
      {$(\rho_2,z_2)$} -- (180-45:1);
    \draw[decorate, decoration={snake, amplitude=1.5pt,
      segment length=5pt}] (-0.4,-0.4) -- (-0.4,0.4);
  \end{tikzpicture}
  \caption{The diagram contributing to $r_{\rho_1,\rho_2}(z_1,z_2)$.}
  \label{fig:R-diagram}
\end{figure}

By topological invariance in the $\Sigma$-directions, we may rescale
the metric on $\Sigma$ so that the crossing is arbitrarily far from
other features of the Wilson line configuration, including the
reflection boundary. Since the theory is infrared free, gauge-field
exchanges between well-separated regions are suppressed in this limit.
To compute $r_{\rho_1,\rho_2}$, it therefore suffices to evaluate the
single gauge-field exchange diagram in Figure~\ref{fig:R-diagram},
with the two Wilson lines taken to be infinitely long straight lines
$\gamma_1$ and $\gamma_2$:
\begin{equation}
  \hbar r_{\rho_1,\rho_2}(z_1,z_2)
  =
  \biggl\langle
    \int_{\gamma_1}\rho_1(A)
    \int_{\gamma_2}\rho_2(A)
  \biggr\rangle_{\Mt}
  =
  \int_{\gamma_1\times\gamma_2}
    (\rho_1\otimes\rho_2)\Deltat.
\end{equation}
Thus,
\begin{equation}
  r_{\rho_1,\rho_2}(z_1,z_2)
  =
  (\rho_1\otimes\rho_2) r(z_1,z_2),
\end{equation}
where
\begin{equation}
  r(z_1,z_2)
  := \frac{1}{\hbar} \int_{\gamma_1\times\gamma_2} \Deltat
  \in \gf \otimes \gf
\end{equation}
is the \emph{classical r-matrix} of the orbifold theory.

We distinguish the contributions to the orbifold propagator according
to the parity of the image index.

For $p\in\Zodd_n$, the image $\beta^p\gamma_2$ is reflected across the
boundary $x=0$. Although the reflected Wilson lines may intersect
other parts of the configuration, these intersections are separated
from the chosen crossing.  Thus, the odd images do not contribute to
the R-matrix in the scaling limit.%
\footnote{Let $L$ be the distance from the crossing to the boundary
  and consider straight segments of length $O(L)$ around the crossing,
  staying a distance of order $L$ from the boundary. For odd images,
  the pullback of the propagator is $O(L^{-4})$, while the integration
  region has area $O(L^2)$. Their contribution to the R-matrix is
  therefore $O(L^{-2})$ and vanishes as $L\to\infty$. For even images,
  the integral converges to a finite limit as the lengths of the
  straight segments tend to infinity. Contributions localized near
  reflection points are instead included in the calculation of the
  K-matrices.}

It remains to evaluate the contributions from the even images. We
parametrize the two straight Wilson lines by
$\gamma_1(s)=(s\sin\theta_1,s\cos\theta_1,z_1)$,
$\gamma_2(t)=(t\sin\theta_2,t\cos\theta_2,z_2)$, $s,t\in\R$.  For
$p\in\Zeven_n$, the action of $\beta^p$ leaves the topological
coordinates unchanged and replaces $z_2$ with $\zeta^pz_2$.  For the
crossing orientation shown in Figure~\ref{fig:R-diagram},
$\sin(\theta_1-\theta_2)>0$, and the change of variables
$(u,v)=(s\sin\theta_1-t\sin\theta_2, s\cos\theta_1-t\cos\theta_2)$
gives $du \, dv = \sin(\theta_1-\theta_2) ds \, dt$. The contribution
to $r$ from the $p$-th image evaluates to
\begin{equation}
  \begin{aligned}
    \frac1\hbar\int_{\gamma_1\times\gamma_2}
    \bigl(1 \otimes(\phi^{-1}\beta^*)^p\bigr)\Delta
    &=
    \frac{C_p}{\pi}\int_{\R^2}
    \frac{\overline{z_1-\zeta^p z_2}\,du\,dv}{(u^2+v^2+|z_1-\zeta^p z_2|^2)^2}
    \\
    &=
    \frac{C_p}{z_1-\zeta^p z_2},
  \end{aligned}
\end{equation}
where
\begin{equation}\label{eq:twisted-casimir}
  C_p=(1\otimes\phi^{-p})C=(-\zeta)^p(\phi^p\otimes1)C.
\end{equation}
Summing over the even images, we obtain
\begin{equation}\label{eq:classical-r}
  r(z_1,z_2)=\sum_{p\in\Zeven_n}
  \frac{C_p}{z_1-\zeta^p z_2}.
\end{equation}
We see that the classical r-matrix is independent of the tangent
angles.

% The orbit-sum form is analogous to that of classical kernels in
% cyclotomic Gaudin models \cite{VY}.

Let us check that our result is consistent with the unitarity and
crossing unitarity relations to order $\hbar$. Using
$C_p^{21} = (-\zeta)^p C_{-p}$, we find
\begin{equation}\label{eq:r-skew-symmetry}
  r^{21}(z_2,z_1) = -r(z_1,z_2),
\end{equation}
which implies unitarity \eqref{eq:geometric-unitarity}.  Taking the
transpose in the first or second tensor factor, we also recover
crossing unitarity \eqref{eq:geometric-crossing-unitarity-1} or
\eqref{eq:geometric-crossing-unitarity-2}, respectively.

\subsection{The K-matrix}
\label{subsec:k-matrix}

We turn to the perturbative calculation of the K-matrix for the
reflection configuration in Figure~\ref{fig:K}.  Identifying $V_\rho$
and $V_{\rho'}$ as vector spaces, we expand the K-matrix in powers of
$\hbar$ as
\begin{align}\label{eq:K-expansion}
  K_{\sigma,\rho}(w,z;\theta)
  =
  \sum_{\alpha = 0}^\infty \hbar^\alpha K^{(\alpha)}_{\sigma,\rho}(w,z;\theta),
\end{align}
with $K^{(0)}_{\sigma,\rho} = 1$.  We will compute the first-order
coefficient
\begin{equation}
  k_{\sigma,\rho}(w,z) := K^{(1)}_{\sigma,\rho}(w,z;\theta).
\end{equation}
As in the case of the R-matrix, we will see that it is independent of
the tangent angle $\theta$ and can be written as
\begin{equation}
  k_{\sigma,\rho}(w,z) = (\sigma \otimes \rho)k(w,z),
\end{equation}
where $k(w,z) \in U(\gf) \otimes U(\gf)$ is the \emph{classical
  k-matrix} of the orbifold theory.

\begin{figure}
  \centering
  \begin{subfigure}[b]{0.28\textwidth}
    \centering
    \begin{tikzpicture}[>=Stealth, font=\scriptsize, line cap=round]
      \def\rad{1.5}
      \def\theta{30}

      \draw[line width=4pt, black!20] (0,-1) -- (0,1);

      \draw[->]
        (0,-1)
        node[above left] {$(\sigma,w)$}
        -- (0,1);

      \draw[-]
        (-\theta:\rad)
        node[right] {$(\rho,z)$}
        -- (0,0);

      \draw[->]
        (0,0) -- (\theta:\rad)
        node[right] {$(\rho',z')$};
      % (a): incident--boundary, center at reflection point
      \draw[line width=.4pt]
        plot[domain=0:1,samples=501,variable=\t]
        ({(.74 + .042*sin(180*8*\t))*cos(-90+60*\t)},
         {(.74 + .042*sin(180*8*\t))*sin(-90+60*\t)});
    \end{tikzpicture}
    \caption{}
    \label{fig:feynman-K-i-b}
  \end{subfigure}
  \begin{subfigure}[b]{0.17\textwidth}
    \centering
    \begin{tikzpicture}[>=Stealth, font=\scriptsize, line cap=round]
      \def\rad{1.5}
      \def\theta{30}

      \draw[line width=4pt, black!20] (0,-1) -- (0,1);

      \draw[->]
        (0,-1)
        -- (0,1);

      \draw[-]
        (-\theta:\rad)
        -- (0,0);

      \draw[->]
        (0,0) -- (\theta:\rad);
      % (b): reflected--boundary, center at reflection point
      \draw[line width=.4pt]
        plot[domain=0:1,samples=501,variable=\t]
        ({(.74 + .042*sin(180*8*\t))*cos(90-60*\t)},
         {(.74 + .042*sin(180*8*\t))*sin(90-60*\t)});
    \end{tikzpicture}
    \caption{}
    \label{fig:feynman-K-r-b}
  \end{subfigure}
  \begin{subfigure}[b]{0.17\textwidth}
    \centering
    \begin{tikzpicture}[>=Stealth, font=\scriptsize, line cap=round]
      \def\rad{1.5}
      \def\theta{30}

      \draw[line width=4pt, black!20] (0,-1) -- (0,1);

      \draw[->]
        (0,-1)
        -- (0,1);

      \draw[-]
        (-\theta:\rad)
        -- (0,0);

      \draw[->]
        (0,0) -- (\theta:\rad);
      % (a): incident--incident, manually plotted wave with exact endpoints
      \begin{scope}[rotate=-\theta]
        \draw[line width=.4pt]
          plot[domain=0:1,samples=501,variable=\t]
          ({.765 + (.405 + .042*sin(180*13*\t))*cos(180-180*\t)},
           {      (.405 + .042*sin(180*13*\t))*sin(180-180*\t)});
      \end{scope}
    \end{tikzpicture}
    \caption{}
    \label{fig:feynman-K-i-i}
  \end{subfigure}
  \begin{subfigure}[b]{0.17\textwidth}
    \centering
    \begin{tikzpicture}[>=Stealth, font=\scriptsize, line cap=round]
      \def\rad{1.5}
      \def\theta{30}

      \draw[line width=4pt, black!20] (0,-1) -- (0,1);

      \draw[->]
        (0,-1)
        -- (0,1);

      \draw[-]
        (-\theta:\rad)
        -- (0,0);

      \draw[->]
        (0,0) -- (\theta:\rad);
      % (d): incident--reflected, center at reflection point
      \draw[line width=.4pt]
        plot[domain=0:1,samples=501,variable=\t]
        ({(.74 + .042*sin(180*8*\t))*cos(-\theta+2*\theta*\t)},
         {(.74 + .042*sin(180*8*\t))*sin(-\theta+2*\theta*\t)});
    \end{tikzpicture}
    \caption{}
    \label{fig:feynman-K-i-r}
  \end{subfigure}
  \begin{subfigure}[b]{0.17\textwidth}
    \centering
    \begin{tikzpicture}[>=Stealth, font=\scriptsize, line cap=round]
      \def\rad{1.5}
      \def\theta{30}

      \draw[line width=4pt, black!20] (0,-1) -- (0,1);

      \draw[->]
        (0,-1)
        -- (0,1);

      \draw[-]
        (-\theta:\rad)
        -- (0,0);

      \draw[->]
        (0,0) -- (\theta:\rad);
      % (e): reflected--reflected, manually plotted wave with exact endpoints
      \begin{scope}[rotate=\theta]
        \draw[line width=.4pt]
          plot[domain=0:1,samples=501,variable=\t]
          ({.765 + (.405 + .042*sin(180*13*\t))*cos(180+180*\t)},
           {      (.405 + .042*sin(180*13*\t))*sin(180+180*\t)});
      \end{scope}
    \end{tikzpicture}
    \caption{}
    \label{fig:feynman-K-r-r}
  \end{subfigure}
  \caption{The diagrams contributing to $k_{\sigma,\rho}(w,z)$.}
  \label{fig:feynman-K}
\end{figure}
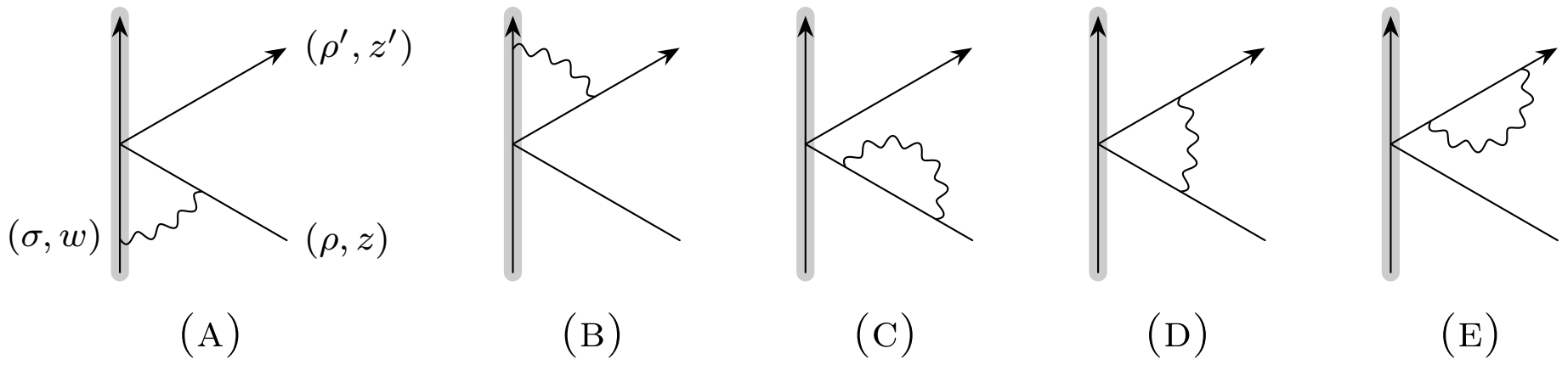

There are five diagrams contributing to $k(w,z)$, as shown in
Figure~\ref{fig:feynman-K}. The first two describe gauge-field
exchange between the boundary line and (a) the incident branch or (b)
the reflected branch, giving a contribution
$k_b(w,z) \in \gf \otimes \gf$.  The remaining three
describe gauge-field exchange along the reflecting bulk line itself,
with the two endpoints of the propagator lying (c) both on the
incident branch, (d) on different branches, or (e) both on the
reflected branch. These diagrams give a contribution
$k_s(z)\in U(\gf)$ quadratic in the Lie algebra
generators.  Altogether,
\begin{equation}
  \label{eq:classical-k}
  k(w,z) = k_b(w,z) + 1 \otimes k_s(z).
\end{equation}
At $w=0$, $k(0,z)\in U(\gf^\phi)\otimes U(\gf)$, so the classical
k-matrix can also be evaluated in boundary representations of
$G^\Phi$.

By equivariance, the contributions from diagrams (a) and (b) can be
combined into a single integral
\begin{equation}
  \hbar k_b(w,z)
  =\int_{\eta\times\gamma}\Deltat
  =\sum_{p\in\Z_n}
  \int_{\eta\times\gamma}
  \bigl(1 \otimes(\phi^{-1}\beta^*)^p\bigr)\Delta,
\end{equation}
where $\eta$ and $\gamma$ are reference lifts of the boundary line and
the reflecting bulk line to the covering theory, respectively.  The
integrals can be evaluated as in the R-matrix calculation, with an
additional minus sign for odd images due to the reversal of the
crossing orientation:
\begin{equation}\label{eq:k-boundary}
 k_b(w,z) = r(w,z) - s(w,z),
\end{equation}
where
\begin{equation}\label{eq:classical-s}
 s(z_1,z_2)
 =\sum_{p\in\Zodd_n}
 \frac{C_p}{z_1-\zeta^p z_2}.
\end{equation}
Using $C_p^{21}=(-\zeta)^p C_{-p}$ again, we find
\begin{equation}
  \label{eq:s-symmetry}
  s^{21}(z_2,z_1) = s(z_1,z_2).
\end{equation}

To evaluate the self-line contribution from diagrams (c)--(e), we
parametrize the reference lift of the reflecting line by
$\gamma(s)=(-s\sin\theta,s\cos\theta,z)$, $s\in\R$, $0<\theta<\pi/2$.
The segments $s<0$ and $s>0$ project to the incident and reflected
branches, respectively. The three diagrams correspond to the
integration regions $t<s<0$, $t<0<s$, and $0<t<s$.  Their
contributions can be combined into a single integral over the
path-ordered domain $s>t$:
\begin{equation}
  \hbar k_s(z)
  =\mu\left(\int_{s>t}(\gamma\times\gamma)^*
    \Deltat\right),
\end{equation}
where $\mu\colon U(\gf)\otimes U(\gf)
\to U(\gf)$ denotes multiplication.

Using the method-of-images formula with the images acting on the
second argument, we see that the even images do not contribute because
their tangent vectors are parallel to that of the reference lift. For
$p\in\Zodd_n$, the change of variables
$(u,v) = (-(s+t)\sin\theta, (s-t)\cos\theta)$ maps the ordered domain
$s>t$ to the half-plane $v>0$.  Since the integrand is even in $v$,
the integral is half of the full-plane integral in the R-matrix
calculation, with the opposite sign due to the crossing
orientation. Summing over the odd images, we obtain
\begin{equation}\label{eq:k-self}
  k_s(z)
  % =-\frac12\sum_{p\in\Zodd_n}
  % \frac{\mu(C_p)}{z-\zeta^p z}
  =-\frac12\mu\bigl(s(z,z)\bigr).
\end{equation}
The result is independent of the tangent angle $\theta$.

As a consistency check, we verify \eqref{eq:K-crossing-relation} to
order $\hbar$.  By \eqref{eq:r-skew-symmetry},
$r_{\rho',\sigma}^{21}(z',w) = -r_{\sigma,\rho'}(w,z')
=-s_{\sigma,\rho}(w,z)$, where the last equality follows from the
definitions of $r$ and $s$.  Hence, the first-order contributions from
the two R-matrices in \eqref{eq:K-crossing-relation} sum to
$r_{\sigma,\rho}(w,z)+r_{\rho',\sigma}^{21}(z',w)
=r_{\sigma,\rho}(w,z)-s_{\sigma,\rho}(w,z) =
(k_b)_{\sigma,\rho}(w,z)$.  Together with the self-line contribution
from the K-matrix with trivial boundary representation, they reproduce
$k_{\sigma,\rho}(w,z)$.

\subsection{The Yang--Baxter equation at order $\hbar^2$}
\label{subsec:perturbative-ybe}

We now verify the Yang--Baxter equation \eqref{eq:yang-baxter} to
order $\hbar^2$.  The equation holds automatically at order
$\hbar$. At order $\hbar^2$, the contributions from the second-order
coefficients of the R-matrices cancel, leaving the classical
Yang--Baxter equation
\begin{equation}\label{eq:cybe}
    [r^{12},r^{13}] + [r^{12},r^{23}] + [r^{13},r^{23}] = 0,
\end{equation}
where $r^{ij}$ denotes $r(z_i,z_j)$ acting in the $i$-th and
$j$-th tensor factors of $U(\gf)^{\otimes3}$.  (More
precisely, the order-$\hbar^2$ part of \eqref{eq:yang-baxter} is the
image of \eqref{eq:cybe} under $\rho_1\otimes\rho_2\otimes\rho_3$.)

\begin{proposition}
The classical r-matrix \eqref{eq:classical-r}
satisfies the classical Yang--Baxter equation \eqref{eq:cybe}.
\end{proposition}

\begin{proof}
  The invariance of the bilinear form implies
  $[x\otimes1+1\otimes x,C]=0$, $x\in\gf$.  Consequently,
  \begin{equation}
    [C^{12},C^{13}]
    = [C^{13},C^{23}]
    = -[C^{12},C^{23}].
  \end{equation}
  Recall that $(\phi^{-p}\otimes\phi^{-p})C = (-\zeta)^p C$.  Under the
  algebra automorphism $1\otimes\phi^{-p}\otimes\phi^{-(p+q)}$, the
  above identities become
  \begin{equation}\label{eq:twisted-casimir-identities}
    [C_p^{12},C_{p+q}^{13}] = -(-\zeta)^p[C_p^{12},C_q^{23}],
    \qquad
    [C_{p+q}^{13},C_q^{23}] = -[C_p^{12},C_q^{23}].
  \end{equation}
  The left-hand side of \eqref{eq:cybe} is therefore
  \begin{multline}
    \sum_{p,q\in\Zeven_n}
     [C_p^{12},C_q^{23}]
     \biggl(
       - \frac{\zeta^p}{(z_1-\zeta^p z_2)(z_1-\zeta^{p+q}z_3)}
       \\
       + \frac{1}{(z_1-\zeta^p z_2)(z_2-\zeta^q z_3)}
       - \frac{1}{(z_1-\zeta^{p+q}z_3)(z_2-\zeta^q z_3)}
     \biggr)
     = 0.
\end{multline}
\end{proof}

\subsection{The reflection equation at order $\hbar^2$}
\label{subsec:perturbative-reflection}

Next we verify the reflection equation \eqref{eq:reflection-equation}
to order $\hbar^2$. By the relations $R_{2'1'}=R_{12}$ and
$R_{1'2}=R_{2'1}$, the equation holds automatically at order $\hbar$,
and the contributions from the second-order coefficients of the R- and
K-matrices cancel. The remaining terms give the classical reflection
equation
\begin{equation}\label{eq:classical-reflection-equation}
  [r^{12},k^{01}+k^{02}]
  +[s^{12},k^{02}-k^{01}]
  -[k^{01},k^{02}]
  -[r^{12},s^{12}]=0,
\end{equation}
where the tensor factors $0,1,2$ correspond to the boundary line and
the two bulk lines.  Note that the first-order coefficient of
$R_{2'1}$ is $-s_{\rho_1,\rho_2}(z_1,z_2)$, as explained at the end of
Section \ref{subsec:k-matrix}.

For the proof of \eqref{eq:classical-reflection-equation}, we will
need the following variants of the classical Yang--Baxter equation.

\begin{lemma}\label{lem:mixed-yang-baxter}
  \begin{align}
    [s^{12},s^{13}] - [s^{12},r^{23}] - [s^{13},r^{23}]
    &=0,\label{eq:mixed-yb-1}
    \\
    [s^{12},r^{13}] - [s^{12},s^{23}] - [r^{13},s^{23}]
    &=0,\label{eq:mixed-yb-2}
    \\
    [r^{12},s^{13}]+[r^{12},s^{23}] +[s^{13},s^{23}]
    &=0.\label{eq:mixed-yb-3}
  \end{align}
\end{lemma}

\begin{proof}
  From the definitions of $r$ and $s$ and \eqref{eq:twisted-casimir},
  we have $(\phi^{-1}\beta^*\otimes 1)r=-s$ and
  $(1\otimes\phi^{-1}\beta^*)r=s$.  The identities
  \eqref{eq:mixed-yb-1}--\eqref{eq:mixed-yb-3} follow by applying
  $\phi^{-1}\beta^*$ to the first, second, and third factors of
  \eqref{eq:cybe}, respectively.
\end{proof}

\begin{proposition}
  \label{prop:classical-reflection}
  The classical r- and k-matrices given by
  \eqref{eq:classical-r}, \eqref{eq:classical-k},
  \eqref{eq:k-boundary}, \eqref{eq:classical-s}, and \eqref{eq:k-self}
  satisfy the classical reflection equation
  \eqref{eq:classical-reflection-equation}.
\end{proposition}

\begin{proof}
  Recall the decomposition $k^{0i}=k_b^{0i}+k_s^i$.  Since $k_s^i$
  acts only in the $i$-th tensor factor,
  $[k_s^1,k_s^2] =[k_b^{01},k_s^2] =[k_s^1,k_b^{02}]=0$.  Together
  with the fact that $\gf\cap\C1=\{0\}$ in the zeroth tensor factor,
  these relations imply that \eqref{eq:classical-reflection-equation}
  holds if and only if
  \begin{equation}\label{eq:reflection-boundary-identity}
    [r^{12},k_b^{01}+k_b^{02}]
    +[s^{12},k_b^{02}-k_b^{01}]
    -[k_b^{01},k_b^{02}]=0,
  \end{equation}
  and
  \begin{equation}
    \label{eq:reflection-self-identity}
    [r^{12},k_s^1+k_s^2]
    +[s^{12},k_s^2-k_s^1]
    -[r^{12},s^{12}]=0.
  \end{equation}

  Substituting $k_b^{0i}=r^{0i}-s^{0i}$, the left-hand side of
  \eqref{eq:reflection-boundary-identity} becomes
  \begin{equation}
    \begin{split}
      &-[r^{01},r^{02}]-[r^{01},r^{12}] -[r^{02},r^{12}]
      \\
      &- [s^{01},s^{02}]+[s^{01},r^{12}] +[s^{02},r^{12}]
      \\
      &+ [s^{01},r^{02}]-[s^{01},s^{12}] -[r^{02},s^{12}]
      \\
      &+ [r^{01},s^{02}]+[r^{01},s^{12}] +[s^{02},s^{12}].
    \end{split}
  \end{equation}
  The expressions on the four lines vanish separately by
  \eqref{eq:cybe}, \eqref{eq:mixed-yb-1}, \eqref{eq:mixed-yb-2}, and
  \eqref{eq:mixed-yb-3}, respectively.

  To prove \eqref{eq:reflection-self-identity}, write
  $r(z_1,z_2)=\sum_a X_a\otimes Y_a$ and
  $s(z_1,z_2)=\sum_b U_b\otimes V_b$.  Subtracting
  \eqref{eq:mixed-yb-1} from \eqref{eq:mixed-yb-2}, specializing the
  spectral parameters to $(z_1,z_1,z_2)$, and applying $\mu\otimes 1$,
  we obtain
  \begin{equation}
    \label{eq:reflection-self-1}
    2[r^{12}-s^{12},k_s^1] - \sum_{a,b}\{X_a,U_b\}\otimes[Y_a,V_b]
    = 0,
  \end{equation}
  where $\{X,Y\}=XY+YX$ and we have used \eqref{eq:k-self} and the
  identity $\mu([A,X\otimes 1+1\otimes X])=[\mu(A),X]$ for
  $A\in U(\gf)^{\otimes 2}$ and $X\in U(\gf)$.  By
  \eqref{eq:r-skew-symmetry} and
  \eqref{eq:s-symmetry}, exchanging the two tensor
  factors and their spectral parameters also gives
  \begin{equation}
    \label{eq:reflection-self-2}
    2[r^{12}+s^{12},k_s^2] - \sum_{a,b}[X_a,U_b]\otimes\{Y_a,V_b\}
    = 0.
  \end{equation}
  The sum of the left-hand sides of \eqref{eq:reflection-self-1} and
  \eqref{eq:reflection-self-2} is twice the left-hand side of
  \eqref{eq:reflection-self-identity}, as follows from the identity
  $\{X,U\}\otimes[Y,V]+[X,U]\otimes\{Y,V\} = 2[X\otimes Y,U\otimes
  V]$.
\end{proof}

\section{Examples}
\label{sec:examples}

The general construction developed in the preceding sections
accommodates a wide range of gauge groups, automorphisms, and
representations. In this section, we explore several classes of
examples. In particular, we show that, under suitable conditions,
exact solutions of the Yang–Baxter and reflection equations can be
obtained simply by exponentiating the classical r- and k-matrices.

\subsection{Product groups}
\label{subsec:product-groups}

Let $H$ be a complex Lie group whose Lie algebra $\hf$ is equipped
with a nondegenerate invariant symmetric bilinear form $\kappa$.  Take
$G$ to be the direct product of $d$ copies $H_u$ of $H$,
\begin{equation}
  G=\prod_{u=0}^{d-1}H_u,
\end{equation}
and equip its Lie algebra
$\gf=\bigoplus_{u=0}^{d-1}\hf_u$ with the
weighted bilinear form
\begin{equation}
  \langle X,Y\rangle
  =\sum_{u=0}^{d-1}(-\zeta^{-1})^u
  \kappa(X_u,Y_u).
\end{equation}
Here $X_u$ and $Y_u$ are the components of $X$ and $Y$ in
$\hf_u$, respectively.

Let $d$ be a positive divisor of $n$, and choose an automorphism
$\Psi$ of $H$ such that
\begin{equation}
  \label{eq:product-Psi-order}
  \Psi^{n/d} = 1
\end{equation}
and
\begin{equation}
  \label{eq:product-Psi-scaling}
  \kappa\bigl(\psi(U),\psi(V)\bigr) = (-\zeta^{-1})^d \kappa(U,V),
\end{equation}
where $\psi$ is the Lie algebra automorphism induced by $\Psi$.  We define the
automorphism $\Phi$ by
\begin{equation}
  \Phi(h_0,h_1,\ldots,h_{d-1})
  :=(\Psi(h_{d-1}),h_0,\ldots,h_{d-2}).
\end{equation}
Conditions \eqref{eq:product-Psi-order} and
\eqref{eq:product-Psi-scaling} are equivalent to $\Phi^n=1$ and
$\langle\phi(X),\phi(Y)\rangle=-\zeta^{-1}\langle X,Y\rangle$,
respectively.

The fixed subgroup of $\Phi$ is the diagonally embedded copy of
$H^\Psi$ in $G$:
\begin{equation}
  G^\Phi=\{(h,\ldots,h)\mid h\in H^\Psi\}
  \simeq H^\Psi.
\end{equation}
The fixed subgroup of $\Phi^2$ depends on the parity of $d$:
\begin{equation}
  G^{\Phi^2}=
  \begin{cases}
    \{(h,k,\ldots,h,k)\mid h,k\in H^\Psi\}
    \simeq H^\Psi\times H^\Psi,
    & d\text{ even},\\
    \{(h,\Psi(h),\ldots,\Psi(h),h)\mid h\in H^{\Psi^2}\}
    \simeq H^{\Psi^2},
    & d\text{ odd}.
  \end{cases}
\end{equation}

For $U\in\hf$ and $u=0,\ldots,d-1$, denote by $U^{(u)}$ its image
under the inclusion of $\hf$ into the summand $\hf_u$ of $\gf$, and
extend this notation to all integer indices by setting
\begin{equation}
  U^{(u+d)}=\psi(U)^{(u)}.
\end{equation}
With this convention, the action of $\phi$ is simply given by
\begin{equation}
  \phi(U^{(u)})=U^{(u+1)}.
\end{equation}
Choosing dual bases $\{t_a\}$ and $\{t^a\}$ of $\hf$ with
respect to $\kappa$, we find
\begin{equation}\label{eq:product-Cp}
  C_p=\sum_{u=0}^{d-1}(-\zeta)^u
  \sum_a t_a^{(u)}\otimes(t^a)^{(u-p)}
  \in\bigoplus_{u\in\Z_d}
  \hf_u\otimes\hf_{u-p},
\end{equation}
where the subscripts of $\hf$ are understood modulo $d$.  The
classical r- and k-matrices are obtained by substituting
\eqref{eq:product-Cp} into the general formulas of
Section~\ref{sec:feynman}.

The tensor $C_p$ has a nonzero component in
$\hf_u\otimes\hf_v$ if and only if $p \equiv u-v$
modulo $d$.  Since $d$ divides $n$, the natural projection
$\Z_n\to\Z_d$ is surjective, and the congruence has a solution
$p\in\Z_n$ for every pair of indices $u,v$.  Recall from
\eqref{eq:classical-r} and \eqref{eq:classical-s} that $r$
and $s$ involve the tensors $C_p$ with $p\in\Zeven_n$ and
$p\in\Zodd_n$, respectively. If $d$ is even, the congruence requires
$p$ and $u-v$ to have the same parity.  Hence $r$ couples summands
whose indices have the same parity, whereas $s$ couples summands whose
indices have opposite parity.  If $d$ is odd, any solution $p$ gives
another solution $p+d$ of opposite parity. Hence both $r$ and $s$
couple all pairs of summands.

\subsection{Filtered Lie algebras}
\label{subsec:filtered-lie-algebras}

For a suitable class of filtered Lie algebras, the classical r- and
k-matrices of the orbifold theory have strictly positive filtration
degrees. We exploit this property to construct exact solutions of the
Yang–Baxter and reflection equations in filtered representations
satisfying certain conditions.

\subsubsection{Filtrations and representations}

Suppose that the Lie algebra $\gf$ of $G$ admits a descending
filtration
\begin{equation}
  \cdots\supseteq\gf_\alpha
  \supseteq\gf_{\alpha+1}\supseteq\cdots,
  \qquad
  [\gf_\alpha,\gf_\beta]
  \subseteq\gf_{\alpha+\beta},
\end{equation}
with $\gf_\alpha=\gf$ for $\alpha\ll0$ and
$\gf_\alpha=0$ for $\alpha\gg0$.
We assume that the automorphism $\phi$ preserves the filtration,
\begin{equation}
  \phi(\gf_\alpha)=\gf_\alpha,
\end{equation}
and that there exists a positive integer $\Delta$ such that
\begin{equation}
  \gf_\alpha^\perp \subseteq \gf_{\Delta+1-\alpha}
\end{equation}
for all $\alpha\in\Z$, where the orthogonal complement is taken with
respect to the invariant bilinear form on $\gf$.

Choose a basis $\{t_a\}$ of $\gf$ adapted to the filtration,
and let $\{t^a\}$ be its dual basis. If $t_a$ has filtration degree
$\alpha_a$, then
\begin{equation}
  t^a\in\gf_{\alpha_a+1}^\perp
  \subseteq\gf_{\Delta-\alpha_a}.
\end{equation}
Since $\phi$ preserves the filtration, it follows that
\begin{equation}
  C_p=\sum_a t_a\otimes\phi^{-p}(t^a)
  \in\sum_{\alpha+\beta=\Delta}
  \gf_\alpha\otimes\gf_\beta.
  \label{eq:Cp-filtration}
\end{equation}
With respect to the induced filtrations on $U(\gf)$ and its tensor
powers, $C_p$ has degree at least $\Delta$, and hence so do $r$,
$s$, $k_b$, and $k_s$.

Consider representations $\rho_i$ of $G$ on filtered vector spaces
\begin{equation}
  V_i=V_{i,0}\supseteq V_{i,1}\supseteq\cdots
  \supseteq V_{i,\gamma_i+1}=0
\end{equation}
compatible with the filtration of $\gf$ in the sense that
\begin{equation}
  \rho_i(\gf_\alpha)V_{i,\beta}
  \subseteq V_{i,\alpha+\beta}.
\end{equation}
Here $V_{i,\alpha}=V_i$ for $\alpha\leq0$ and $V_{i,\alpha}=0$ for
$\alpha>\gamma_i$.  The operators $r_{\rho_i,\rho_j}(z_i,z_j)$ and
$s_{\rho_i,\rho_j}(z_i,z_j)$ raise the degree on $V_i\otimes V_j$ by
at least $\Delta$.

Similarly, consider a boundary representation $\sigma$ on a filtered
vector space
\begin{equation}
  W=W_0\supseteq W_1\supseteq\cdots
  \supseteq W_{\delta+1}=0,
\end{equation}
where $W_\alpha=W$ for $\alpha\leq0$ and
$W_\alpha=0$ for $\alpha>\delta$.
If $w\neq0$, we require
\begin{equation}
  \sigma(\gf_\alpha)W_\beta
  \subseteq W_{\alpha+\beta}.
\end{equation}
If $w=0$, the fixed subalgebra $\gf^\phi$ inherits the
filtration $\{\gf_\alpha^\phi\}_{\alpha\in\Z}$,
and we require
\begin{equation}
  \sigma(\gf_\alpha^\phi)W_\beta
  \subseteq W_{\alpha+\beta}.
\end{equation}
Notably, if $w=0$ and $\gf_1^\phi=0$, the boundary representation
$\sigma$ can be chosen arbitrarily by taking $\delta=0$.  Under these
conditions, $k_{\sigma,\rho_i}(w,z_i)$ raises the degree on
$W\otimes V_i$ by at least $\Delta$.

\subsubsection{Exact solutions of the Yang--Baxter and reflection equations}

Under the above assumptions, we can construct exact solutions of
the Yang--Baxter and reflection equations by exponentiating the
classical r- and k-matrices.

\begin{proposition}
  \label{prop:filtered-exact-RK}
  The operators
  \begin{align}
    R_{\rho_i,\rho_j}(z_i,z_j)
    &=\exp\bigl(\hbar r_{\rho_i,\rho_j}(z_i,z_j)\bigr),\\
    K_{\sigma,\rho_i}(w,z_i)
    &=\exp\bigl(\hbar k_{\sigma,\rho_i}(w,z_i)\bigr)
  \end{align}
  satisfy the Yang--Baxter equation \eqref{eq:yang-baxter} on
  $V_1\otimes V_2\otimes V_3$ and the reflection equation
  \eqref{eq:reflection-equation} on $W\otimes V_1\otimes V_2$ provided
  that $\gamma_1+\gamma_2+\gamma_3<4\Delta$ and
  $\delta+\gamma_1+\gamma_2<4\Delta$, respectively.
\end{proposition}

\begin{proof}
  Each of the operators appearing in the exponents of the R- and
  K-matrices raises the filtration degree by at least $\Delta$.
  Under the respective conditions on $\gamma_1+\gamma_2+\gamma_3$
  and $\delta+\gamma_1+\gamma_2$, any product of four such operators
  vanishes. Thus, both sides of each equation are polynomials in
  $\hbar$ of degree at most three.

  Let $f_L(\hbar)$ and $f_R(\hbar)$ denote the left- and right-hand
  sides of either equation. The classical Yang--Baxter and reflection
  equations imply $f_L(\hbar)-f_R(\hbar)=O(\hbar^3)$. Moreover, we
  have $f_L(-\hbar)=f_R(\hbar)^{-1}$ since the exponential factors in
  $f_L(\hbar)$ and $f_R(\hbar)$ appear in reverse order. It follows
  that
  \begin{equation}
    \begin{split}
      f_L(-\hbar)-f_R(-\hbar)
      &=f_R(\hbar)^{-1}
        \bigl(f_L(\hbar)-f_R(\hbar)\bigr)f_L(\hbar)^{-1}\\
      &=f_L(\hbar)-f_R(\hbar)+O(\hbar^4).
    \end{split}
  \end{equation}
  The coefficient of $\hbar^3$ in $f_L(\hbar)-f_R(\hbar)$ must
  therefore vanish, and $f_L(\hbar)=f_R(\hbar)$.
\end{proof}

A natural question is whether perturbative calculations of the R- and
K-matrices to all orders in $\hbar$ reproduce the above exact
solutions. We leave this question for future work.

\subsection{Cotangent groups}
\label{subsec:cotangent-groups}

Cotangent groups are examples of Lie groups whose Lie algebras admit
filtrations of the type considered in
Section~\ref{subsec:filtered-lie-algebras}.
Proposition~\ref{prop:filtered-exact-RK} applies to the adjoint
representation and yields exact solutions of the Yang–Baxter and
reflection equations. (In the noncyclotomic setting, Yangians and
their universal R-matrices for cotangent Lie algebras have been
constructed in~\cite{AN}.) Cotangent groups also admit a class of
representations on spaces of functions, providing geometric
realizations of the classical r- and k-matrices as differential
operators.

\subsubsection{Construction and the classical r- and k-matrices}

Let $H$ be a complex Lie group with Lie algebra $\hf$, and let
\begin{equation}\label{eq:cotangent-group}
  G=H\ltimes\hf^*
\end{equation}
be the cotangent group with the multiplication law
\begin{equation}\label{eq:cotangent-multiplication}
  (h,\xi)(k,\eta)
  =\bigl(hk,\xi+\eta\circ\operatorname{Ad}_{h^{-1}}\bigr).
\end{equation}
Its Lie algebra $\gf=\hf\ltimes\hf^*$ has
the Lie bracket
\begin{equation}\label{eq:cotangent-bracket}
  [(U,\xi),(V,\eta)]
  =\bigl([U,V],\operatorname{ad}_U^*\eta
               -\operatorname{ad}_V^*\xi\bigr),
\end{equation}
where $\operatorname{ad}_U^*\eta=-\eta\circ\operatorname{ad}_U$.
Choosing a basis $\{t_a\}$ of $\hf$ and its dual basis
$\{t^a\}$ in $\hf^*$, we can express the commutation
relations as
\begin{equation}\label{eq:cotangent-commutators}
  [t_a,t_b]=f_{ab}{}^ct_c,
  \qquad
  [t_a,t^b]=-f_{ac}{}^bt^c,
  \qquad
  [t^a,t^b]=0,
\end{equation}
where $f_{ab}{}^c$ are the structure constants of $\hf$.

The Lie algebra $\gf$ carries the canonical nondegenerate
invariant symmetric bilinear form
\begin{equation}\label{eq:cotangent-form}
  \langle(U,\xi),(V,\eta)\rangle=\xi(V)+\eta(U).
\end{equation}
Let $\Psi$ be an automorphism of $H$ satisfying $\Psi^n=1$, and let
$\psi$ be the Lie algebra automorphism induced by $\Psi$. The map
\begin{equation}\label{eq:cotangent-Phi}
  \Phi(h,\xi)=\bigl(\Psi(h),-\zeta^{-1}\xi\circ\psi^{-1}\bigr)
\end{equation}
defines an automorphism of $G$ such that $\Phi^n=1$, and the induced
Lie algebra automorphism
\begin{equation}
  \phi(U,\xi)=\bigl(\psi(U),-\zeta^{-1}\xi\circ\psi^{-1}\bigr)
\end{equation}
satisfies $\langle\phi(X),\phi(Y)\rangle
=-\zeta^{-1}\langle X,Y\rangle$ for $X,Y\in\gf$.

Consider the filtration of $\gf$ given by
\begin{equation}
  \gf_\alpha=
  \begin{cases}
    \gf & \alpha\leq0,\\
    \hf^* & \alpha=1,\\
    0 & \alpha\geq2.
  \end{cases}
\end{equation}
The automorphism $\phi$ preserves the filtration, and the bilinear
form satisfies $\gf_\alpha^\perp=\gf_{2-\alpha}$.
Thus, the assumptions on the filtered Lie algebra in the preceding
subsection are satisfied with $\Delta=1$.

The fixed subgroups of $\Phi$ and $\Phi^2$ are given by
\begin{equation}\label{eq:cotangent-fixed}
  G^{\Phi^\ell}=H^{\Psi^\ell}\ltimes
  \bigl\{\xi\in\hf^*\mid
  \xi\circ\psi^\ell=(-\zeta^{-1})^\ell\xi\bigr\},
  \qquad \ell=1,2.
\end{equation}

Set $m=n/2$ and choose the basis $\{t_a\}$ of $\hf$ to consist
of eigenvectors of $\psi$, with
\begin{equation}
  \psi(t_a)=(-1)^{c_a}\zeta^{b_a}t_a,
  \qquad
  b_a\in\{0,\ldots,m-1\},\quad c_a\in\{0,1\}.
\end{equation}
Define
\begin{equation}\label{eq:cotangent-Cpm}
  \CC_\pm(z_1,z_2)
  =\sum_{a:\,(-1)^{c_a}=\pm1}\Bigl(
    z_1^{b_a}z_2^{m-1-b_a}t_a\otimes t^a
    +z_1^{m-1-b_a}z_2^{b_a}t^a\otimes t_a
  \Bigr).
\end{equation}
Since
\begin{equation}
  \phi(t_a)=(-1)^{c_a}\zeta^{b_a}t_a,
  \qquad
  \phi(t^a)=(-1)^{c_a}\zeta^{m-1-b_a}t^a,
\end{equation}
we have
\begin{equation}\label{eq:cotangent-Cp}
  C_p=\CC_+(1,\zeta^{-p})
      +(-1)^p\CC_-(1,\zeta^{-p}).
\end{equation}
Using the identities%
\footnote{Since $\zeta^2$ is a primitive $m$-th root of unity, the
  numbers $\zeta^p$ with $p\in\Zeven_n$ are precisely the roots of
  $x^m=1$. Likewise, $\zeta^p$ with $p\in\Zodd_n$ are the roots of
  $x^m=-1$. The rational functions $mx^{m-1-b}/(x^m\mp1)$ have
  simple poles at the respective roots $x=\zeta^p$, with residues
  $\zeta^{-pb}$. The identities follow from their partial fraction
  decompositions by setting $x=z_1/z_2$.}
\begin{equation}\label{eq:cotangent-partial-fractions}
  \sum_{p\in\Zeven_n} \frac{\zeta^{-pb}}{z_1-\zeta^p z_2}
  =\frac{mz_1^{m-1-b}z_2^b}{z_1^m-z_2^m},
  \quad
  \sum_{p\in\Zodd_n} \frac{\zeta^{-pb}}{z_1-\zeta^p z_2}
  =\frac{mz_1^{m-1-b}z_2^b}{z_1^m+z_2^m},
\end{equation}
valid for $b\in\{0,\ldots,m-1\}$, we find
\begin{align}
  r(z_1,z_2)
  &=m\frac{\CC_+(z_1,z_2)+\CC_-(z_1,z_2)}
         {z_1^m-z_2^m},
  \label{eq:cotangent-r}\\
  s(z_1,z_2)
  &=m\frac{\CC_+(z_1,z_2)-\CC_-(z_1,z_2)}
         {z_1^m+z_2^m}.
  \label{eq:cotangent-s}
\end{align}

From \eqref{eq:k-boundary} and \eqref{eq:k-self},
\begin{align}
  k_b(w,z)
  &=n\frac{z^m\CC_+(w,z)+w^m\CC_-(w,z)}
           {w^n-z^n},
  \label{eq:cotangent-kb}\\
  k_s(z)
  &=-\frac{n}{8z}
    \mu\bigl(\CC_+(1,1)-\CC_-(1,1)\bigr).
  \label{eq:cotangent-ks}
\end{align}
At $w=0$, the boundary contribution simplifies to
\begin{equation}\label{eq:cotangent-kb-w0}
  \begin{split}
    k_b(0,z)
    &=-\frac nz\CC_+(0,1)
    \\
    &=-\frac nz\left(
      \sum_{a:\,b_a=0,\,c_a=0}t_a\otimes t^a
      +\sum_{a:\,b_a=m-1,\,c_a=0}t^a\otimes t_a
    \right).
  \end{split}
\end{equation}
The first tensor factor belongs to $\gf^\phi$, as expected.

When $\Psi=1$, both $b_a$ and $c_a$ vanish for all $a$.
The fixed subgroups $G^\Phi$ and $G^{\Phi^2}$ coincide and are
isomorphic to $H$ for $n>2$ and to $G$ for $n=2$.
In this case, $\CC_-=0$, so $r$ and $s$ differ only by a
scalar factor and commute. Also, $\CC_+(1,1)=C$, and the
self-line contribution is proportional to the quadratic Casimir
element $\mu(C)$ of $\gf$, which is central in
$U(\gf)$.

\subsubsection{Exact solutions in the adjoint representation}
\label{subsubsec:cotangent-adjoint}

The adjoint representation of $G$ is compatible with the filtration of
$\gf$. Assigning the adjoint representation of $G$ to all Wilson lines
(with its restriction to $G^\Phi$ for boundary Wilson lines at $w=0$),
we have $\gamma_i=\delta=1$, so both inequalities in
Proposition~\ref{prop:filtered-exact-RK} are satisfied.  Moreover, since
$r^3=k^3=0$ in these representations, the exact solutions take the
form
\begin{equation}
  R=1+\hbar r+\frac{\hbar^2}{2}r^2,
  \qquad
  K=1+\hbar k+\frac{\hbar^2}{2}k^2.
\end{equation}

If $\Psi=1$ and $n>2$, $\gf_1^\phi=0$, so at $w=0$ the boundary
representation can be chosen arbitrarily with $\delta=0$.  In this
case, $k^2=0$ and hence $K=1+\hbar k$.

\subsubsection{Representations on spaces of functions}

Let $M$ be a complex manifold equipped with a holomorphic action
of $H$ and an $H$-equivariant holomorphic map
\begin{equation}
  J\colon M\longrightarrow\hf,
\end{equation}
where $H$ acts on $\hf$ by the adjoint action.
The cotangent group $G$ acts on the space $\OC(M)$ of
holomorphic functions on $M$ by
\begin{equation}
  (\rho(h,\xi)f)(x)
  =e^{\xi(J(x))}f(h^{-1}\cdot x).
  \label{eq:cotangent-function-rep}
\end{equation}
The induced Lie algebra action is given by
\begin{equation}
  (\rho(U)f)(x)=(\DC_Uf)(x),
  \qquad
  (\rho(\xi)f)(x)=\xi(J(x))f(x),
  \label{eq:cotangent-function-algebra}
\end{equation}
for $U\in\hf$ and $\xi\in\hf^*$, where
\begin{equation}
  (\DC_Uf)(x)
  =\left.\frac{d}{dt}f(e^{-tU}\cdot x)\right|_{t=0}.
\end{equation}

Holomorphic Hamiltonian $H$-manifolds provide geometric examples.
Suppose that $\hf$ is equipped with an $H$-invariant nondegenerate
symmetric bilinear form, which induces an $H$-equivariant
identification $\hf^*\simeq\hf$.  Under this identification, an
$H$-equivariant moment map
\begin{equation}
  \mu_M\colon M\longrightarrow\hf^*
\end{equation}
gives rise to an $H$-equivariant map $J\colon M\to\hf$.  A standard
example is $M=T^*Q$, equipped with its canonical holomorphic
symplectic structure, where $Q$ is a complex manifold with a
holomorphic action of $H$.  The cotangent lift of the $H$-action is
Hamiltonian and admits a canonical moment map.

Since the elements of $\hf$ act as vector fields and
those of $\hf^*$ as multiplication operators, the
classical r- and k-matrices obtained in
\eqref{eq:cotangent-r},
\eqref{eq:cotangent-kb} and
\eqref{eq:cotangent-ks}
are realized as differential operators of order at most one.
The construction of exact solutions of the Yang--Baxter and
reflection equations in these representations will be
investigated elsewhere.

\section{The case of odd \texorpdfstring{$n$}{n}}
\label{sec:odd-order}

In this final section, we discuss how the construction developed for
even $n$ extends to the case of odd $n$. A distinctive feature of
the odd-$n$ case is that reflection of a bulk line preserves its
spectral parameter, opening the way to a new class of integrable
boundary conditions. At the same time, the preservation of the
spectral parameter imposes additional constraints on the perturbative
construction of Wilson lines crossing the reflection locus.

\subsection{The orbifold theory and integrable lattice models}
\label{subsec:odd-orbifold}

Let $n$ be odd and set $\zeta=e^{2\pi i/n}$ as before. The transformation
$\beta$ now has order $2n$, and the orbifold group decomposes as
\begin{equation}
  \langle\beta\rangle
  =\langle\beta^2\rangle\times\langle\beta^n\rangle
  \simeq\Z_n\times\Z_2.
\end{equation}
The two factors act independently on $C$ and $\Sigma$, respectively:
\begin{equation}
  \beta^2(x,y,z)=(x,y,\zeta^2z),
  \qquad
  \beta^n(x,y,z)=(-x,y,z).
\end{equation}
The construction of the orbifold theory follows
Section~\ref{subsec:orbifold-theory} almost verbatim, with the
condition $\Phi^n=1$ replaced by $\Phi^{2n}=1$. The condition
\eqref{eq:bilinear-form-scaling} on the bilinear form remains
unchanged. The action functional takes the same form as in the
even-$n$ case, except for the normalization factor:
\begin{equation}
  S_{\Mt}[\At]=\frac{1}{2n}S_M[A].
\end{equation}

We can choose fundamental domains in $\Sigma$ and $C$ independently
because the orbifold group is a direct product. We take
\begin{equation}
  \FC=\{x\ge0,\ z\ne0,\ 0\le\arg z<2\pi/n\}
  \cup\{x\ge0,\ z=0\}.
\end{equation}
Unlike in the even-$n$ case, points with $x=0$ and $z\ne0$ have a
nontrivial stabilizer $\langle\beta^n\rangle$, so the gauge group at
these points is reduced to $G^{\Phi^n}$. At $z=0$, the stabilizers are
the same subgroups as in the even-$n$ case, namely
$\langle\beta^2\rangle$ for $x\ne0$ and $\langle\beta\rangle$ for
$x=0$. The gauge groups at different loci are summarized in
Table~\ref{tab:odd-reduced-gauge-groups}.

\begin{table}
  \centering
  \begin{tabular}{c|cc}
    & $z\ne0$ & $z=0$ \\
    \hline
    $x\ne0$ & $G$ & $G^{\Phi^2}$ \\
    $x=0$ & $G^{\Phi^n}$ & $G^\Phi$
  \end{tabular}
  \caption{Gauge groups at different loci of the odd-$n$ orbifold.}
  \label{tab:odd-reduced-gauge-groups}
\end{table}

Wilson lines are constructed following
Section~\ref{subsec:wilson-lines}, with the image index $p$ now
ranging over $\Z_{2n}$. A bulk Wilson line crossing $x=0$ is
represented in the fundamental domain by applying $\beta^n$ to the
component in $x<0$. Reflection therefore acts on the label of a bulk
line by
\begin{equation}
  (\rho,z)\longmapsto(\rho',z')=(\rho\circ\Phi^{-n},z).
\end{equation}
A Wilson line and its image under $\beta^n$ intersect in $M$ at the
point of reflection. Such intersections potentially lead to singular
self-interaction diagrams in perturbation theory. We examine this
issue in Section~\ref{subsec:odd-rk-matrices}.

A boundary line labeled by $(\sigma,w)$ carries a representation
$\sigma$ of $G^{\Phi^n}$ for $w\ne0$ and of $G^\Phi$ for $w=0$.
In contrast to the even-$n$ case, a boundary Wilson line at $w\ne0$
cannot in general be deformed into the bulk.

The construction of transfer matrices in
Section~\ref{subsec:transfer-matrices} applies to the odd-$n$ case,
with the difference being that the horizontal line retains its
spectral parameter upon reflection. The commutativity of the transfer
matrices follows from topological invariance, provided that the
requisite quantum Wilson lines are well defined. We examine the
perturbative conditions for their construction in the next subsection.

\subsection{R- and K-matrices}
\label{subsec:odd-rk-matrices}

The calculation of the R-matrix is essentially unchanged from that in
Section~\ref{subsec:r-matrix}. Again, only even images contribute,
giving the classical r-matrix
\begin{equation}\label{eq:odd-r}
  r(z_1,z_2)=\sum_{p\in\Zeven_{2n}}
  \frac{C_p}{z_1-\zeta^p z_2}.
\end{equation}
The topological argument for the Yang--Baxter equation in
Section~\ref{subsec:r-matrix-ybe} applies without modification.  In
the proof of the classical Yang--Baxter equation in
Section~\ref{subsec:perturbative-ybe}, one need only replace
$\Zeven_n$ by $\Zeven_{2n}$.

The classical k-matrix retains the decomposition
\eqref{eq:classical-k}.  Repeating the calculation of
Section~\ref{subsec:k-matrix}, we obtain the boundary contribution
\eqref{eq:k-boundary}, with $r$ given by \eqref{eq:odd-r} and
\begin{equation}\label{eq:odd-s}
  s(z_1,z_2)=\sum_{p\in\Zodd_{2n}}
  \frac{C_p}{z_1-\zeta^p z_2}.
\end{equation}
By equivariance of the orbifold propagator,
$k_b(w,z)\in\gf^{\phi^n}\otimes\gf$ for $w\ne0$, and
$k_b(0,z)\in\gf^\phi\otimes\gf$.

The calculation of the self-line contribution requires special care in
the odd-$n$ case. The method of images formally gives
\begin{equation}
  -\frac12\sum_{p\in\Zodd_{2n}}
  \frac{\mu(C_p)}{(1-\zeta^p)z}.
\end{equation}
The term with $p=n$ is singular because $\zeta^n=1$. We seek a
condition on the bulk representation $\rho$ under which the
contribution from this image vanishes.

Let $\gf_\pm=\ker(\phi^n\mp1)$. Since $(-\zeta^{-1})^n=-1$, the
involution $\phi^n$ satisfies
$\langle\phi^n(X),\phi^n(Y)\rangle=-\langle X,Y\rangle$.  It follows
that $\gf_+$ and $\gf_-$ are complementary Lagrangian subspaces of
$\gf$. Choose bases $\{e_a\}$ of $\gf_+$ and $\{f^a\}$ of $\gf_-$ that
are dual with respect to $\langle-,-\rangle$.  Then
\begin{equation}
  C_n=(1\otimes\phi^{-n})C
  =\sum_a(f^a\otimes e_a-e_a\otimes f^a),
\end{equation}
and hence
\begin{equation}
  \mu(C_n)=-\chi,
\end{equation}
where
\begin{equation}\label{eq:odd-chi}
  \chi := \sum_a[e_a,f^a] \in \gf_-.
\end{equation}
The contribution from the $n$-th image therefore vanishes in a bulk
representation $\rho$ if and only if
\begin{equation}\label{eq:odd-chi-condition}
  \rho(\chi)=0.
\end{equation}
In particular, the condition is satisfied for every representation if
$\gf_+$ is unimodular.%
\footnote{A Lie algebra $\mathfrak g$ is called unimodular if
  $\operatorname{Tr}_{\mathfrak g}(\operatorname{ad}_X)=0$ for all
  $X\in\mathfrak g$. By invariance of the bilinear form,
  $\langle\chi,X\rangle =\sum_a\langle f^a,[X,e_a]\rangle
  =\operatorname{Tr}_{\mathfrak g_+}(\operatorname{ad}_X)$ for
  $X\in\mathfrak g_+$. Since the pairing between $\mathfrak g_+$ and
  $\mathfrak g_-$ is nondegenerate, $\mathfrak g_+$ is unimodular if
  and only if $\chi=0$.}

Motivated by the above calculation, we define
\begin{equation}\label{eq:odd-k-self}
  k_s(z):=-\frac12\sum_{p\in\Zodd_{2n}\setminus\{n\}}
  \frac{\mu(C_p)}{(1-\zeta^p)z}.
\end{equation}
For a bulk representation satisfying \eqref{eq:odd-chi-condition}, the
self-line contribution to the classical k-matrix obtained from the
Feynman diagrams is given by $\rho(k_s(z))$.

\begin{proposition}
  The classical r- and k-matrices defined above satisfy the classical
  reflection equation \eqref{eq:classical-reflection-equation} in bulk
  representations $\rho_1$ and $\rho_2$ and any boundary
  representation $\sigma$ if and only if
  \begin{equation}\label{eq:odd-obstruction-condition}
    (\rho_1\otimes\rho_2)[C_p,C_{p+n}]=0
  \end{equation}
  for all $p \in \Zeven_{2n}$.
\end{proposition}

\begin{proof}
  The identities \eqref{eq:r-skew-symmetry} and
  \eqref{eq:s-symmetry} remain valid, as do the mixed
  Yang--Baxter identities in Lemma~\ref{lem:mixed-yang-baxter}.

  As in Section~\ref{subsec:perturbative-reflection}, we decompose the
  classical reflection equation into
  \eqref{eq:reflection-boundary-identity} and
  \eqref{eq:reflection-self-identity}. The proof of
  \eqref{eq:reflection-boundary-identity} carries over without
  modification to the odd-$n$ case. It remains to establish the
  condition under which \eqref{eq:reflection-self-identity} holds.

  In the proof of Proposition~\ref{prop:classical-reflection}, we derived
  \eqref{eq:reflection-self-1} by subtracting \eqref{eq:mixed-yb-1}
  from \eqref{eq:mixed-yb-2}, specializing the spectral parameters
  to $(z_1,z_1,z_2)$, and applying $\mu\otimes1$. We then obtained
  \eqref{eq:reflection-self-2} by exchanging the two tensor factors
  and their spectral parameters. The sum of the left-hand sides of
  \eqref{eq:reflection-self-1} and \eqref{eq:reflection-self-2} is
  twice the left-hand side of \eqref{eq:reflection-self-identity}.

  We follow the same procedure in the odd-$n$ case, except that we
  specialize the spectral parameters to $(z_1,z_1+\varepsilon,z_2)$
  and extract the term of order $\varepsilon^0$. The sum of the
  left-hand sides of the counterparts of
  \eqref{eq:reflection-self-1} and \eqref{eq:reflection-self-2}
  is twice the left-hand side of \eqref{eq:reflection-self-identity}
  plus additional terms arising from the pole term
  $-C_n^{12}/\varepsilon$ in $s^{12}(z_1,z_1+\varepsilon)$.
  The left-hand side of \eqref{eq:reflection-self-identity} equals
  minus one half of the sum of the additional terms.

  The additional terms are linear in $\partial_{z_i}r(z_1,z_2)$
  and $\partial_{z_i}s(z_1,z_2)$, $i=1,2$, with coefficients
  independent of the spectral parameters. Since $n$ is odd and
  $\zeta^{p+n}=\zeta^p$, we can write
  \begin{equation}
    s(z_1,z_2)=\sum_{p\in\Zeven_{2n}}
    \frac{C_{p+n}}{z_1-\zeta^p z_2}.
  \end{equation}
  The left-hand side of \eqref{eq:reflection-self-identity} is
  therefore a linear combination of $(z_1-\zeta^p z_2)^{-2}$ with
  coefficients independent of the spectral parameters.
  Noting that only $-[r^{12},s^{12}]$ contributes to the double
  poles at $z_1=\zeta^p z_2$ for fixed $z_2\ne0$, we find
  \begin{equation}\label{eq:odd-obstruction}
    [r^{12},k_s^1+k_s^2]+[s^{12},k_s^2-k_s^1]-[r^{12},s^{12}]
    =
    -\sum_{p\in\Zeven_{2n}}
    \frac{[C_p,C_{p+n}]}{(z_1-\zeta^p z_2)^2}.
  \end{equation}
  Since the poles are distinct, the assertion follows.
\end{proof}

The condition \eqref{eq:odd-chi-condition} ensures that the classical
k-matrix in the representation $\rho$ is reproduced by the
perturbative calculation.  The condition
\eqref{eq:odd-obstruction-condition}, on the other hand, guarantees
that the classical r- and k-matrices satisfy the classical reflection
equation.  Neither condition addresses possible obstructions at higher
orders in $\hbar$.

\subsection{Examples}
\label{subsec:odd-examples}

We revisit the examples of Section~\ref{sec:examples} to illustrate
how the two conditions obtained in the preceding subsection can be
satisfied. Along the way, we extend our construction of exact
solutions of the Yang–Baxter and reflection equations to the odd-$n$
case.

\subsubsection{Product groups}

The product group construction in Section~\ref{subsec:product-groups}
extends to the odd-$n$ case by taking $d$ to be a divisor of $2n$ and
replacing the condition $\Psi^{n/d}=1$ by $\Psi^{2n/d}=1$.
Suppose that $d$ is even so that $n\not\equiv0\pmod d$.

Recall from \eqref{eq:product-Cp} that
$C_p\in\bigoplus_{u\in\Z_d}\hf_u\otimes\hf_{u-p}$.  Since
$u\not\equiv u-n\pmod d$, the two tensor factors of each summand of
$C_n$ belong to distinct Lie algebra summands of $\gf$ and
commute. Together with $C_n^{21}=-C_n$, the commutativity implies
$\mu(C_n)=\mu(C_n^{21})=-\mu(C_n)$ and hence $\chi = 0$.

Furthermore, since $u-p\not\equiv u-p-n\pmod d$, the tensors $C_p$ and
$C_{p+n}$ have no nonzero components in common with respect to the
decomposition $\gf\otimes\gf=\bigoplus_{u,v\in\Z_d}\hf_u\otimes\hf_v$.
If $\rho_1$ and $\rho_2$ are each nontrivial on only one factor of
$G$, at least one of $(\rho_1\otimes\rho_2)C_p$ and
$(\rho_1\otimes\rho_2)C_{p+n}$ vanishes for each $p$.  Hence the
condition \eqref{eq:odd-obstruction-condition} is satisfied for this
class of bulk representations.

\subsubsection{Filtered Lie algebras}

The construction of Section~\ref{subsec:filtered-lie-algebras}
extends to the odd-$n$ case, with the only modification that for
$w\ne0$ the filtration on the boundary representation must be
compatible with the induced filtration on $\gf^{\phi^n}$
rather than with that on $\gf$.

Since $C_p$ has degree at least $\Delta$, $\mu(C_n)$ has degree at
least $\Delta$ and the commutator $[C_p,C_{p+n}]$ has degree at least
$2\Delta$. Thus, the conditions \eqref{eq:odd-chi-condition} and
\eqref{eq:odd-obstruction-condition} are satisfied if
$\gamma_i<\Delta$ and $\gamma_1+\gamma_2<2\Delta$, respectively.

Proposition~\ref{prop:filtered-exact-RK} applies equally to odd $n$,
provided that the classical reflection equation holds.

\subsubsection{Cotangent groups}

For the cotangent groups of Section~\ref{subsec:cotangent-groups}, we have
$\Phi^n(h,\xi)=(h,-\xi)$ for odd $n$. Thus, $\gf_+=\hf$ and
$\gf_-=\hf^*$.  Suppose that $\hf$ itself admits a nondegenerate
invariant symmetric bilinear form, and choose the basis $\{t_a\}$ to
be orthonormal with respect to the bilinear form. The structure
constants $f_{ab}{}^c$ are then totally antisymmetric. The commutation
relations \eqref{eq:cotangent-commutators} give $[t_a,t^a]=0$
for each $a$, hence $\chi = \sum_a[t_a,t^a]=0$.

The condition \eqref{eq:odd-obstruction-condition} is satisfied for
the adjoint representation.  We have
\begin{equation}
  \begin{aligned}
    [C,C_n]
    &=\left[
      \sum_a(t_a\otimes t^a+t^a\otimes t_a),\,
      \sum_b(t^b\otimes t_b-t_b\otimes t^b)
    \right]\\
    &=2\sum_{a,b}\bigl(
      t_at^b\otimes t^at_b-t^at_b\otimes t_at^b
    \bigr).
  \end{aligned}
\end{equation}
Using the commutation relations \eqref{eq:cotangent-commutators}
in the orthonormal basis, we find that $t_at^b$ and $t^at_b$ act
identically in the adjoint representation, and hence
$(\operatorname{ad}\otimes\operatorname{ad})[C,C_n]=0$.
Since $[C_p,C_{p+n}]=(1\otimes\phi^{-p})[C,C_n]$ and
$\operatorname{ad}_{\phi^{-p}(X)}=\phi^{-p}\operatorname{ad}_X\phi^p$,
we have
\begin{equation}
    (\operatorname{ad}\otimes\operatorname{ad})[C_p,C_{p+n}]
    =(1\otimes\phi^{-p})
    \bigl((\operatorname{ad}\otimes\operatorname{ad})[C,C_n]\bigr)
    (1\otimes\phi^p)
    =0.
\end{equation}

Since $\gf_1^{\phi^n}=0$ and $\gf^\phi\subseteq\gf^{\phi^n}$, the
boundary representation can be chosen arbitrarily with $\delta=0$,
including at $w\ne0$. Applying Proposition~\ref{prop:filtered-exact-RK}
with $\Delta=\gamma_i=1$, we obtain exact solutions of the same form
as in the case $\delta=0$ discussed in
Section~\ref{subsubsec:cotangent-adjoint}.

\end{document}